\documentclass[12pt,a4paper,aps,prd,preprint,superscriptaddress,nofootinbib]{revtex4-1}
\usepackage[utf8]{inputenc}
\usepackage{graphicx}
\usepackage{amssymb}
\usepackage{textcomp}
\usepackage{amsmath}
\usepackage{tabularx}
\usepackage{bm}
\usepackage{times}
\usepackage{slashed}
\usepackage{booktabs}
\usepackage{multirow}
\usepackage{verbatim}
\usepackage{cancel}
\usepackage{subfigure}
\usepackage[normalem]{ulem}
\usepackage{graphicx}
\usepackage{float}
\usepackage{fvextra}
\usepackage{multirow}
\usepackage[colorlinks=true, pdfstartview=FitV, linkcolor=blue, citecolor=blue, urlcolor=blue]{hyperref}
\allowdisplaybreaks[4]
\usepackage{xcolor}
\usepackage{enumitem}
\usepackage[skins,breakable]{tcolorbox}
\definecolor{agentbg}{HTML}{F8FAFC}
\definecolor{agentborder}{HTML}{CBD5E1}
\definecolor{agentpillbg}{HTML}{EFF6FF}
\definecolor{agentpillborder}{HTML}{BFDBFE}
\definecolor{agentpilltext}{HTML}{1D4ED8}

\newtcolorbox{agentbox}[1][Coding agent]{
  enhanced,
  breakable,
  colback=agentbg,
  colframe=agentborder,
  boxrule=0.7pt,
  arc=5pt,
  left=10pt, right=10pt, top=6pt, bottom=6pt,
  before skip=8pt, after skip=8pt,
  before upper={\setlength{\topsep}{0pt}\setlength{\partopsep}{0pt}\setlength{\parskip}{0pt}},
  overlay unbroken and last={
    \node[
      anchor=south east,
      xshift=-7pt, yshift=5pt,
      fill=agentpillbg,
      draw=agentpillborder,
      line width=0.5pt,
      text=agentpilltext,
      font=\sffamily\scriptsize\bfseries,
      rounded corners=2.5pt,
      inner xsep=5pt, inner ysep=2pt
    ] at (frame.south east) {#1};
  },
}
\usepackage{listings}

\lstdefinestyle{terminal}{
    language=bash,
    basicstyle=\ttfamily\small,
    backgroundcolor=\color{gray!10},
    frame=none,
    breaklines=true,
    columns=fullflexible,
    keepspaces=true,
    showstringspaces=false,
    xleftmargin=0.8em,
    xrightmargin=0.8em,
    framexleftmargin=0.8em,
    framexrightmargin=0.8em,
    aboveskip=0.8em,
    belowskip=0.8em
}

\def\lsim{\mathrel{\raise.3ex\hbox{$<$\kern-.75em\lower1ex\hbox{$\sim$}}}}
\def\gsim{\mathrel{\raise.3ex\hbox{$>$\kern-.75em\lower1ex\hbox{$\sim$}}}}

\definecolor{orange}{rgb}{1,0.5,0}

\begin{document}

\title{AI-assisted machine learning for collider phenomenology: workflow and skill}

\author{Yikai Feng}
\email{2512496@mail.nankai.edu.cn}
\affiliation{
School of Physics, Nankai University, Tianjin 300071, China
}

\author{Tong Li}
\email{litong@nankai.edu.cn}
\affiliation{
School of Physics, Nankai University, Tianjin 300071, China
}

\author{Zhuoni Qian}
\email{zhuoniqian@hznu.edu.cn}
\affiliation{
School of Physics, Hangzhou Normal University, Hangzhou, Zhejiang 311121, China
}

\author{Man Yuan}
\email{yuanman@mail.nankai.edu.cn}
\affiliation{
School of Physics, Nankai University, Tianjin 300071, China
}

\begin{abstract}
In this work we present \texttt{MLCollider}, a reusable artificial intelligence (AI) agent skill that automates machine learning (ML) analyses for collider phenomenology.
By design, it is independent of any specific new physics model.
Once users provide simulated signal and background event files and specify their analysis requirements in natural language, the AI coding agent performs the full ML analysis, from event selection and classifier training to the calculation of expected event yields and projected sensitivities.
The agent records the settings confirmed by the user in an analysis card.
A key feature of \texttt{MLCollider} is that it provides the complete analysis code in an executable Jupyter notebook.
Users can inspect the code and intermediate results at each step and independently reproduce the entire analysis.
We validate \texttt{MLCollider} in searches for invisible and diphoton decays of axion-like particles at the high-luminosity LHC.
Given the same event samples and analysis settings, three combinations of coding agents and large language models reproduce the optimal score cuts of a human implemented boosted decision tree analysis.
Their projected $2\sigma$ coupling sensitivities agree well with the human work results in both channels.
Holding the agent and language model fixed, we find that boosted decision trees, deep neural networks, and random forests may produce different coupling sensitivities even when they achieve similar signal-background separation.
\end{abstract}

\maketitle

\tableofcontents

\newpage

\section{Introduction}

Many recent studies have explored the potential of artificial intelligence (AI) agents and large language models (LLMs) for research in collider phenomenology.
One very recent work developed an end-to-end AI agent (named COLLIDERAGENT)~\cite{Qiu:2026iby} to carry out a standard collider phenomenology workflow. It starts from a theoretical Lagrangian and proceeds through Monte Carlo event generation, detector simulation, and event selection to statistical inference.
Some other studies have packaged specific expertise into reusable workflows or skills that guide AI agents through specialized calculations and analyses~\cite{He:2026jjb,Esmail:2026jpb,Guo:2026ifi,Desai:2026nmx,Xiao:2026gal,Wu:2026sgx,Huang:2026cnn,Menzo:2026enc}.
For instance, DrSai~\cite{He:2026jjb} implements a multi-agent system designed for experimental analyses at BESIII, automating physics workflows to measure $J/\psi$ decay branching fractions.
CoLLM~\cite{Esmail:2026jpb} uses LLMs to generate event selection code and automate deep-learning workflows for signal-background discrimination in collider analyses.
Similarly, SMEFT-Pheno-Agent~\cite{Guo:2026ifi} applies machine learning (ML) specifically to collider phenomenology within the Standard Model effective field theory (SMEFT), focusing on projected bounds on individual Wilson coefficients.

In this work, we present \texttt{MLCollider}, a reusable AI-assisted machine learning (ML) skill for collider physics.
Our work focuses on the analysis stage of collider phenomenology and provides a common ML-driven procedure for analyzing event data from any user-supplied new physics models.
For each study, the user supplies the relevant event data and analysis settings, and an AI agent processes the data and runs the selected machine learning algorithm.
Given event data provided by the user, the agent-LLM combination organizes multivariate classification, event yield calculations, and projected sensitivity estimates under specified statistical prescriptions.
The classification component is formulated within a supervised ML framework.
During training, the ML classifier learns a discriminating function from labeled signal and background events using selected observables.
The skill supports several widely used classification algorithms, including boosted decision tree (BDT)~\cite{Roe:2004na}, random forest (RF)~\cite{Breiman:2001hzm}, and deep neural network (DNN)~\cite{LeCun:2015pmr}.
BDTs and RFs are tree-based ensemble methods, whereas DNNs are neural-network models that constitute a common class of deep learning methods.
The selected classifier provides the signal-background separation used in subsequent event-yield and sensitivity calculations.
It is trained under the specified pre-processing, data-partition, and training settings.
We assess the validity and reproducibility of \texttt{MLCollider} by comparing BDT results obtained with different agent-LLM combinations against a human work for specific new physics benchmark. We also investigate the classifier dependence of \texttt{MLCollider} within a chosen agent-LLM.

The skill contains analysis instructions, configuration templates, reference material, and executable Python tools.
It is publicly available on GitHub with the accompanying code~\footnote{The skill, code, and guides are available at \url{https://github.com/ikavon/MLCollider}~\cite{MLCollider}.}
The users hold full control to specify the physics problem, provide the complete MadGraph5\_aMC@NLO (MG5)~\cite{Alwall:2014hca} output directory, and confirm the analysis assumptions.
The agent sets up the working environment, prepares the analysis configuration, checks for missing information, and invokes the tools under the confirmed settings.
An executable Jupyter notebook containing the analysis code and numerical results is returned to users for independent execution and comparison.
We will explain how to install the skill and provide a worked example of how to use it for a specific physics process.

Our framework is deliberately not tied to any particular new physics model architecture. It can be interfaced with arbitrary user-defined models, so that the choice of interested physics problem remains entirely in the hands of the user. At the same time, it fully exploits what ML brings to collider event analysis. It has the ability to learn non-trivial correlations among final-state objects, and achieve strong signal-background discrimination without relying on hand-crafted observables. In this way, generality and performance are not traded off against one another. The framework offers a single environment in which users retain complete flexibility while still benefiting from state-of-the-art analysis capabilities.

The rest of this paper is organized as follows. In Sec.~\ref{sec:II}, we introduce the structure and operational logic of our agent-assisted machine learning workflow for collider phenomenology, \texttt{MLCollider}. Sec.~\ref{sec:III} shows how to install the skill and run a benchmark analysis using a natural-language prompt. In Sec.~\ref{sec:IV}, we test the validity of \texttt{MLCollider} using an ALP physics benchmark. We also study the classifier dependence of the agent-assisted collider analysis. Finally, in Sec.~\ref{sec:Con}, we summarize our conclusions.

\section{Agent-assisted collider analysis workflow}
\label{sec:II}

In this section, we introduce the structure and operational logic of our agent-assisted machine learning workflow for collider phenomenology, \texttt{MLCollider}.

\begin{figure*}[t]
\centering
\includegraphics[width=1.0\textwidth]{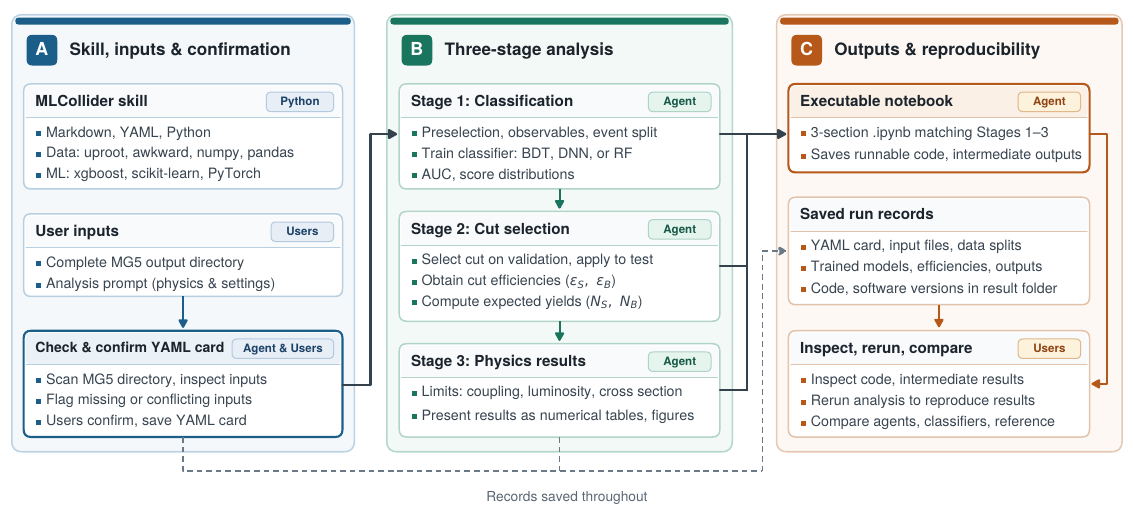}
\caption{
Overview of the agent-assisted collider analysis workflow implemented in \texttt{MLCollider}.
The top-right label in each box indicates the implementation language (Python) or who carries out the step (users, coding agent).
Solid arrows follow the main analysis flow, whereas dashed arrows show that the YAML card and execution records are saved to the result directory throughout.
}
\label{fig1:workflow}
\end{figure*}

Fig.~\ref{fig1:workflow} shows an overview of the workflow implemented in \texttt{MLCollider} and its three components
\begin{enumerate}[label=(\Alph*), ref=\Alph*]
\item \textit{Skill, inputs, and confirmation}. The \texttt{MLCollider} skill is built using Markdown instructions, YAML templates, and Python-based data-analysis and machine-learning packages. \texttt{MLCollider} accepts a complete MG5 output directory together with an analysis prompt provided by the user. The agent inspects the inputs, flags any missing or conflicting entries, and works with the user to confirm and save a reusable YAML analysis card.
\item \textit{Three-stage analysis}. The analysis part of \texttt{MLCollider} is divided into three stages. Stage~1 applies pre-selection, constructs observables, splits the event data, trains the specified classifier (BDT, DNN, or RF), and evaluates the area under the receiver operating characteristic curve (AUC)~\cite{Fawcett:2006} and score distributions.
Stage~2 determines the score cut on the validation sample, applies it to the test sample to obtain the signal and background cut efficiencies ($\epsilon_S$, $\epsilon_B$), and computes the expected event yields ($N_S$, $N_B$).
Stage~3 calculates the projected limits on coupling parameters or required luminosity, and presents the results as numerical tables and figures.
\item \textit{Outputs and reproducibility}. The agent saves the runnable code and intermediate outputs in a Jupyter notebook (\texttt{.ipynb}) matching Stages~1-3. The confirmed YAML card, input file records, data splits, trained models and software versions are stored in a dedicated result directory.
Users can inspect the code and intermediate outputs, and rerun the analysis to reproduce the results.
\end{enumerate}

We will explain the role of each component in details in the following subsections.

\subsection{Skill, inputs, and confirmation}
\label{subsec:II.A}

The analysis workflow of \texttt{MLCollider}, from event loading and observable construction to classifier training, event yield calculation, and plotting, is primarily implemented in Python programming language.
The skill combines Markdown instructions, YAML templates, and standard Python libraries.
Core data processing and numerical calculations are based on NumPy~\cite{Harris:2020xlr} and pandas~\cite{pandas2024}, while Uproot~\cite{Roy:2023gzp} and Awkward~\cite{Pivarski:2020qcb} provide optional support for reading Delphes ROOT files.
For machine learning, we use XGBoost~\cite{Chen:2016btl} to train BDTs, and scikit-learn~\cite{Pedregosa:2011ork} to train RF classifiers. PyTorch~\cite{Paszke:2019xhz} is used to implement the DNN classifier.

The workflow directly loads user-generated event files in common collider formats, including parton-level LHE files, detector-level LHCO files, Delphes ROOT trees, and tabular CSV files.
The workflow requires a complete MG5 output directory containing the event files, simulation cards, and run records.
The agent systematically searches the directory tree, and inspects the relevant cards and run banners.
It collects process definitions, generation settings, event counts, and cross sections into an input inventory for the user to confirm.
Compared with manually locating and extracting this information, the automated procedure is intended to improve the efficiency and accuracy of input preparation.
The agent presents the collected inventory to the user for confirmation and flags any missing or conflicting inputs before the affected calculation proceeds.

For each study, a YAML analysis card records the input samples, their signal or background assignments, the physics processes, and the scan points. It also includes the observables, pre-selection, data partitions, classifier settings, normalization inputs, statistical prescription, and requested outputs.
The agent prepares this card from the user's natural-language instructions following the procedures and templates supplied with the skill.

Once the required input data are available, the user specifies the analysis, training, and calculation settings through an analysis prompt, and the agent records them in the YAML card.
More complete and precise instructions impose tighter constraints on the analysis, so that the resulting calculation follows the intended procedure more closely.
The agent also verifies whether the supplied event files and analysis tools support the required observables and pre-selection, so that any missing inputs can be resolved before training begins.
Similarly, because the expected signal and background event yields depend on process specific cross sections and weighting factors, the agent checks the normalization inputs separately for each physics process.
For each process, the YAML card records the adopted cross section, its units and source, whether it already includes the relevant decay branching fractions, and any additional normalization factors.
The way in which these factors combine depends on the physics process and on the definition of the cross section.
The user and the agent therefore check these choices together before proceeding, with follow-up discussion if needed.
The card also specifies the integrated luminosity, the unit conversions needed to compute event yields, and the statistical significance formula used to estimate the sensitivity.

Confirmation proceeds stage by stage according to the requirements of each calculation.
Once sample assignments and training settings are confirmed, classification can run without waiting for the normalization and statistical inputs needed for event yields and sensitivities.
Before each stage, the analysis tools inspect the required configuration fields for missing or conflicting entries and report any issues through the agent for user clarification.
These checks verify the completeness and consistency of the configuration rather than the validity of the physical assumptions, which remains the researcher's responsibility.
The agreed analysis card is saved with the study so subsequent agent sessions can recover the settings without relying on the original conversation.

\subsection{Three-stage analysis}
\label{subsec:II.B}

The analysis progress proceeds in three stages, as illustrated in the middle column of Fig.~\ref{fig1:workflow}.
In Stage~1, the event samples are loaded, and the observables specified in the analysis card are constructed based on the available event information.
Basic cuts have been applied in the run card of MG5 during event generation, so the supplied event samples already pass an initial selection.
Users can also specify any additional selection cuts clearly in the analysis prompt, and the agent automatically applies them to the loaded events.
Basic object-level kinematics (such as transverse momentum $p_T$, pseudo-rapidity $\eta$, azimuthal angle $\phi$ and missing transverse energy) can be directly read from the event files.
For other common kinematic observables, such as invariant masses, the agent automatically calls Python tools to compute them from the four-momenta, provided that the training observables are clearly specified in the prompt.
For a new physics process that requires higher-level observables, users can define them explicitly in the prompt file so that the agent implements them by calling Python tools from the Scikit-HEP library~\cite{Rodrigues:2020syo} before training proceeds.

Pre-selection cuts are then applied.
The selected events are divided into training, validation, and test samples according to the configured data partition settings.
The workflow then requires to train one or more classifiers, such as BDTs, DNNs, or RFs, using the specified observables and training settings.
For each classifier, the YAML card records the random seed, data partition, feature set, and classifier hyperparameters (such as tree depth, learning rate, network architecture, and so on).
In the analyses presented in this work, these hyperparameters are specified in the analysis prompt rather than automatically tuned or selected.
Accordingly, the validation sample is used to control when training stops and to select the optimal score cut in Stage~2.
To switch classifiers (e.g., BDT, DNN, or RF) or adjust hyperparameters, users simply specify the desired algorithm and parameters in the analysis prompt, and the agent updates the YAML analysis card accordingly without manual code edits.
Classification performance is evaluated on the test sample using the AUC and the score distributions of signal and background, with both validation and test scores retained for Stage~2.

In Stage~2, the classification results are used to calculate the expected numbers of signal and background events.
For each process, the pre-selection efficiency is evaluated separately from the conditional classifier efficiency.
Based on the specified scan grid, significance definition, and optimization objective, the classifier score threshold (cut) is chosen on the validation sample.
Once determined, the cut is applied to the independent test sample to obtain the corresponding classifier efficiencies.
These efficiencies, together with the pre-selection efficiencies, are combined with the per-process cross sections, applicable branching fractions, additional normalization factors, and integrated luminosity recorded in the analysis card.
Each background process is normalized individually before the contributions are summed.

In Stage~3, the expected event yields are converted into the final physics outputs under the specified statistical prescription.
Depending on the study, these outputs include cross section limits, the integrated luminosity required to reach a target significance, or sensitivities to specific model parameters. The resulting tables and figures are exported according to the user's specification, with the underlying numerical data saved for inspection and comparison.

\subsection{Outputs and reproducibility}
\label{subsec:II.C}

A key feature of this workflow is the generation of reproducible analysis code, allowing users to inspect and repeat the calculations performed by the agent.
To this end, the workflow produces an executable Jupyter notebook that records the computational procedure and its numerical results.
Organized into three sections matching Stage~1 (event processing and classification), Stage~2 (cut selection and event yields), and Stage~3 (final physics results), the notebook invokes the corresponding Python tools under the settings recorded in the analysis card.
Rather than providing only the final results, the notebook and accompanying code preserve the steps of the analysis, allowing users to understand how the results were obtained, examine the intermediate calculations, and reproduce the agent's work by rerunning the analysis.

For every run, the analysis card, input metadata, data partitions, classifier configuration, and numerical outputs are archived in a dedicated result directory.
Input file records identify the exact event samples used, while the saved partition records specify the assignment of events to the training, validation, and test samples.
In addition, the result directory stores the trained models and software versions, together with the exported classifier predictions and selection efficiencies. The summary results are also recorded in the Jupyter notebook.
Reproducing a run requires access to the original event samples, the corresponding analysis tools, and a compatible software environment, since fixing the random seed alone does not guarantee bitwise-identical numerical outputs across different software versions or computing platforms.

A shared analysis card also enables direct cross-agent comparisons.
With the input samples, physics assumptions, training settings, normalization inputs, and statistical prescription held fixed, differences between the results generated by different agents can be examined directly.
In Sec.~\ref{sec:IV}, we apply this procedure to a specific collider phenomenology study and compare the results from different agent and LLM model combinations with a manually implemented reference analysis.
Such comparisons test whether agents faithfully reproduce the prescribed calculation, rather than re-evaluating the physics model itself or the reliability of the resulting bounds.

\section{Installation and quick start}
\label{sec:III}

In the previous section, we introduced the design of \texttt{MLCollider}.
It packages our experience in machine learning into a structured workflow for data analysis in collider phenomenology, which is organized according to standard agent skill conventions.
Because of the compatibility of agent skills, it can be deployed across different coding-agent environments rather than on a single platform.
We have tested \texttt{MLCollider} with several mainstream coding agents, including Codex~\cite{OpenAI:Codex}, Claude Code~\cite{Anthropic:ClaudeCode}, WorkBuddy~\cite{Tencent:WorkBuddy}, Trae~\cite{ByteDance:Trae}, and Antigravity~\cite{Google:Antigravity}, paired with multiple LLMs such as GPT~\cite{OpenAI:GPT}, Gemini~\cite{Google:Gemini}, Qwen~\cite{Alibaba:Qwen}, and DeepSeek~\cite{DeepSeek:LLM}.
These tests confirm that the skill runs reliably in different environments, and we expect that other coding agents and LLMs not listed here also support it.

\begin{figure*}[t]
    \centering
    \includegraphics[width=\textwidth]{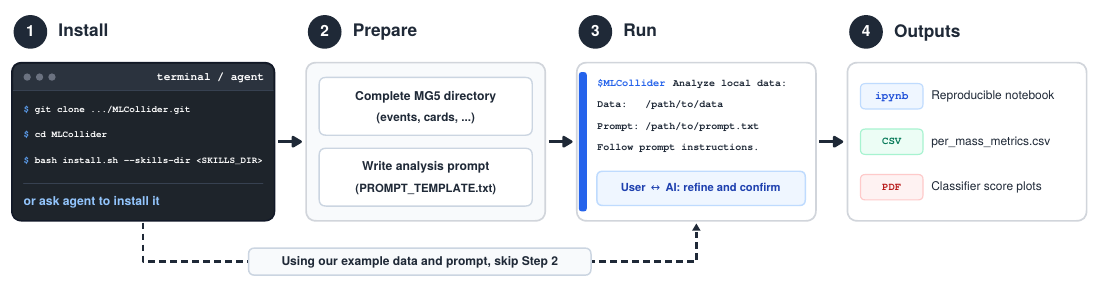}
    \caption{Simplified flowchart for \texttt{MLCollider}, consisting of four steps.
    (1)~\textit{Install}: install the skill from the repository via a terminal or coding agent. (2)~\textit{Prepare}: prepare a complete MG5 output directory containing the event files and associated collider information, and fill in an analysis prompt using the provided template.
    (3)~\textit{Run}: invoke \texttt{MLCollider}, specify the paths to the local data and analysis prompt, and instruct the agent to follow the stated requirements; the agent then inspects the inputs, refines and confirms the configuration with the user.
    (4)~\textit{Outputs}: collect the reproducible Jupyter notebook recording the training procedure, together with numerical results, the analysis card, and signal-background score plots.
    When using our data and prompt as a practice example, users can follow the dashed shortcut to skip Step~2.}
    \label{fig:quickstart}
\end{figure*}

To show how to use \texttt{MLCollider} in an analysis, we provide a step-by-step guide to install the skill, execute a benchmark study in a coding-agent environment, and obtain the generated output.
The GitHub repository (\url{https://github.com/ikavon/MLCollider}) contains \texttt{README.md} and \texttt{install.sh} at the root directory and the skill package in \texttt{skills/ml-collider/}.
In addition, the benchmark example data and prompt files are provided as downloadable packages on the GitHub Releases page, a dedicated file release section on the webpage. The skill package contains agent instructions, YAML analysis-card template, interface specifications, executable python tools, and so on.
Fig.~\ref{fig:quickstart} summarizes the four steps from installing the skill, through running the workflow, to obtaining the final results in physics.

The first step is a quick installation of \texttt{MLCollider}.
It can be installed either directly through a coding agent that supports installation from a repository or manually from a terminal.
For agent-assisted installation, users can enter
\begin{agentbox}
\begin{Verbatim}[breaklines=true, breakanywhere=true, fontsize=\small]
Install the MLCollider skill from the skills/ml-collider directory
of https://github.com/ikavon/MLCollider.
Download PROMPT_TEMPLATE.txt to my Desktop.
\end{Verbatim}
\end{agentbox}
\noindent For manual installation, users can clone the repository and run the setup script from its root directory
\begin{tcolorbox}[colback=gray!10,boxrule=0pt,sharp corners]
\begin{Verbatim}[fontsize=\small,formatcom=\bfseries]
git clone https://github.com/ikavon/MLCollider.git
cd MLCollider
bash install.sh --skills-dir ~/.<SKILLS_DIR>
\end{Verbatim}
\end{tcolorbox}
\noindent
Users can replace \texttt{<SKILLS\_DIR>} with the relative path of the target coding agent (e.g., \texttt{codex/skills} for Codex) to install the skill into its skill directory.

The script installs the skill into the local skill directories of the coding-agent environments detected on the machine.
After restarting the coding agent, users can confirm that \texttt{MLCollider} appears among its available skills, and then directly instruct it to check the local Python environment and install any missing packages listed in the \texttt{requirements.txt}
\begin{agentbox}
\begin{Verbatim}[breaklines=true, breakanywhere=true, fontsize=\small]
Use the MLCollider skill to check my local Python environment and
install any missing packages listed in its requirements.txt.

\end{Verbatim}
\end{agentbox}

Secondly, one should prepare the input data and an analysis prompt.
This workflow assumes that Monte Carlo event generation with MG5 has already been completed.
Users provide a complete MG5 output directory containing the simulated event files together with the associated collider and simulation records, such as run cards, banners, and cross section tables.
The coding agent can automatically inspect this directory to locate the required event files and extract the relevant data.
At the same time, users should fill in \texttt{PROMPT\_TEMPLATE.txt} to specify the details of their target physics study.
In particular, the prompt defines the collider setup, the physics model and production or decay processes, the signal and background sample assignments, and the parameter scan points.
It also records the input data level, pre-selection criteria, kinematic observables, classifier and data-partition settings, normalization inputs (e.g., cross sections, branching fractions, and $K$ factors), and statistical significance prescriptions.
The prompt file also specifies the formats of the numerical outputs, as well as the plotting conventions and styles for the sensitivity limit plots and classifier score plots.
The more thoroughly and precisely these requirements are stated in the prompt, the more reliably the agent can complete the workflow.

A simpler way to get started is to download the example we provide in Sec.~\ref{sec:IV} and reproduce our results directly, skipping Step~2 (following the dashed shortcut in Fig.~\ref{fig:quickstart}).
This example is available on the GitHub Releases page of our repository and includes the complete MG5 output folder (\texttt{Data-example}) and the prompt file (\texttt{prompt-aa-BDT.txt}), which users can directly download to their local directory.
Then, users can start Step~3 without preparing the input data or editing the prompt template.

The third step is to run the workflow in the coding-agent.
Users invoke \texttt{MLCollider} in natural language, specifying the paths to the data directory and the analysis prompt file, and instructing the agent to follow the prompt.
For example:
\begin{agentbox}
\begin{Verbatim}[breaklines=true, breakanywhere=true, breaksymbolleft={}, fontsize=\small]
Use the MLCollider skill to complete the analysis according to the prompt file below:
Analysis prompt: /path/to/Data-example/prompt-aa-BDT.txt
Data directory: /path/to/Data-example
\end{Verbatim}
\end{agentbox}
\noindent Guided by the prompt, the agent maps the local paths, scans the MG5 directory tree, extracts the available process information and cross sections, and prepares the YAML analysis card.
Whenever ambiguities, conflicts, or other issues arise in the physics scenario, event samples, normalization conventions, or related analysis settings, the agent pauses execution and interacts with the user.
Once the configuration is confirmed, the agent invokes the python tools to carry out the three-stage analysis shown in Fig.~\ref{fig1:workflow} across all scan points.
Specifically, it constructs the kinematic features and trains the classifier (Stage~1), selects the optimal classifier score cut on the validation sample, fixes that cut to evaluate the signal and background efficiencies on the test sample (Stage~2), and computes the final projected sensitivities together with the requested tables and plots (Stage~3).

The final step is to collect and inspect the generated outputs.
After running the workflow, the generated files are saved in the project directory.
Although numerous files are produced, most of them record how the agent executed the workflow, and the primary outputs for users include four main items:
\begin{itemize}
    \item An executed three-section Jupyter notebook (\texttt{.ipynb}) serves as the main file for users to inspect and reproduce the analysis.
    Its sections correspond to the three stages in Fig.~\ref{fig1:workflow} (training the classifier on the selected observables, selecting the score cut and applying it to the test sample, and computing the final physics results together with the output data and figures), preserving both the executable code and intermediate numerical outputs. Users can check every intermediate calculation and rerun the notebook to obtain consistent results.
    \item Numerical summary tables (such as \texttt{per\_mass\_metrics.csv}) store concrete numerical results at all scan points.
    Taking the example in the next section as an illustration, each row of \texttt{per\_mass\_metrics.csv} records the mass point, the AUC of the test sample, the score cut value, the projected $2\sigma$ coupling sensitivity, and the leading variable along with its mean absolute SHAP value.
    \item The generated figures display the final projected limits in parameter space. Users can also produce their own plots directly from the saved numerical data.
    These results are accompanied by normalized signal-background score distribution plots.
    \item The confirmed YAML analysis card and execution records save the inputs, data splits, classifier settings, and normalization conventions. Users can verify every setting and repeat the analysis later without relying on the original conversation.
\end{itemize}

As emphasized throughout our workflow design, these outputs are not rigid and can be flexibly customized for each study.
Users can freely add, remove, or modify any component or specification of the deliverables, including figure file formats, plotting conventions, axis scales, binning schemes, supplementary diagnostic plots, and etc.
All such customizations can be specified in the initial analysis prompt or requested through a natural-language interaction with the coding agent, without requiring manual modification of the underlying scripts.

\section{Validation and classifier dependence}
\label{sec:IV}

In this section, we test the validity of \texttt{MLCollider} using a collider analysis benchmark and examine how the agent-assisted collider analysis depends on the classifier. We consider an ALP model with flavor-violating couplings to the bottom quark and investigate its collider signatures at the high-luminosity LHC (HL-LHC).
We previously studied this scenario using a manually implemented BDT analysis without AI assistance~\cite{Li:2024thq}.
Here, after defining the benchmark model and analysis setup, we divide the evaluation into two complementary parts.
First, we compare BDT results obtained from different agent-LLM combinations against a human work using the same analysis specification.
Second, we choose one agent-LLM combination and compare the results from three classifiers: BDT, DNN, and RF.
In this way, we separately test whether different agent–LLM combinations reproduce the same BDT result and how the projected sensitivity changes with the classifiers.

\subsection{ALP model and collider signatures}
\label{subsec:ALP}

We adopt the effective ALP interactions which were already studied in the earlier collider work~\cite{Li:2024thq}.
We focus on the ALP flavor-changing transitions between the bottom quark and a lighter down-type quark $q=d,s$.
In general, the SM quark generations can carry distinct Peccei-Quinn charges in the flavor basis~\cite{Davidson:1981zd,Wilczek:1982rv,Davidson:1984ik,Georgi:1986df,Peccei:1986pn,Krauss:1986wx,Geng:1988nc,Celis:2014iua}. As a result, the ALP couples to each quark generation with a different strength. Upon rotating to the mass basis, these unequal couplings are not diagonalized simultaneously with the masses, which leads to off-diagonal ALP couplings at tree-level~\cite{Ema:2016ops,Calibbi:2016hwq,Arias-Aragon:2017eww,Bjorkeroth:2018ipq,delaVega:2021ugs,DiLuzio:2023ndz}.
We treat the flavor-violating ALP couplings to be independent effective parameters and leave the ultraviolet completion unspecified.

The derivative couplings of the ALP field $a$ to fermion mass eigenstates $f_i$ and $f_j$ are parameterized as~\cite{Bauer:2021mvw, Brivio:2017ije,Calibbi:2020jvd}
\begin{equation}
    \mathcal{L}_{af_if_j}
    = \frac{\partial_\mu a}{2 f_a}\bar f_i \gamma^\mu \left(c^V_{ij} + c^A_{ij}\gamma_5\right) f_j \;,
    \label{eq:aff-interactions}
\end{equation}
where $f_a$ is the ALP decay constant, $c^V$ and $c^A$ denote dimensionless vector and axial-vector coupling matrices, respectively, with $c^{V,A}_{ji}=(c^{V,A}_{ij})^*$ enforced by Hermiticity.
The couplings relevant to the bottom quark are $c^{V,A}_{bq}$ and their complex conjugates.
We treat the ALP mass $m_a$ and $f_a$ as independent phenomenological parameters without specifying a ultraviolet completion.
After applying integration by parts and the fermion equation of motion, we have the following equivalent interactions
\begin{equation}
\mathcal{L}_{af_if_j}
= -\frac{i }{2 f_a} a \bar f_i
\left[ c^V_{ij}(m_i-m_j) + c^A_{ij}(m_i+m_j)\gamma_5 \right] f_j \;,
\label{eq:alp-fermion-interactions-onshell}
\end{equation}
where $m_{i,j}$ denote the masses of fermions $f_{i,j}$.
For the ALP coupled to fermions of the same flavor, the vector term vanishes because of $m_i=m_j$, whereas for different flavors both the vector and axial-vector couplings are present.
We consider the ALP interactions between the bottom quark and a lighter down-type quark $q=d,s$.
For these interactions, the mass factors are dominated by bottom mass $m_b$.
We use $c^{V(A)}_{bd}$ as as the benchmark couplings in the following calculations of ALP production.

Given the quark flavor-violating interactions in Eq.~(\ref{eq:alp-fermion-interactions-onshell}), a heavy ALP can be produced in association with a bottom jet and a light jet in the proton-proton collision
\begin{equation}
pp\to b(\bar b)ja\;,
\label{eqn:alp-production}
\end{equation}
where $j$ denotes a light jet, and both bottom and anti-bottom final states are included. We also take into account the invisible and diphoton ALP decay modes for illustration~\cite{Li:2024thq}. The invisible decay mode of ALP can arise in the scenario of ALP
portal to dark matter. Such models have been proposed, for example, in Refs.~\cite{Bharucha:2022lty,Ghosh:2023tyz,Calibbi:2025rpx}.
Their decay branching fractions $\operatorname{BR}(a\to\mathrm{inv.})$ and $\operatorname{BR}(a\to\gamma\gamma)$ are introduced as additional free parameters.
We consider the ALP production at HL-LHC with $\sqrt{s}=14~\mathrm{TeV}$ and an integrated luminosity of $\mathcal{L}=3~\mathrm{ab}^{-1}$. The representative ALP mass benchmarks span from 5 GeV to 1000 GeV.
At each mass point, we train a classifier to distinguish the signal from the relevant SM backgrounds.

For invisible ALP decay $a \to \mathrm{inv.}$, the final states contain a bottom jet, a light jet, and missing transverse momentum.
The SM backgrounds thus include
\begin{equation}
pp\to jjZ,\quad b\bar bZ,\quad jjW^\pm,\quad b\bar bW^\pm,\quad t\bar t\;.
\label{eqn:bkg-inv}
\end{equation}
The $jjZ$ and $b\bar bZ$ backgrounds contribute through the $Z$ boson’s decay into neutrinos $Z\to\nu\bar\nu$ and the mis-identification of one jet. The productions of $jjW^\pm$, $b\bar bW^\pm$ and $t\bar t$ with $W$ boson's leptonic decay also contribute to reducible backgrounds if the charged lepton escapes identification.
Following ref.~\cite{FebresCordero:2009xzo, Campbell:2003hd, Ahrens:2011px}, We rescale the leading-order background cross sections by their $K$ factors to approximate higher-order QCD corrections, using $K_{jjZ}=1.3$~\cite{Campbell:2003hd}, $K_{b\bar bZ}=1.6$~\cite{FebresCordero:2009xzo}, $K_{jjW}=2.3$~\cite{Campbell:2003hd}, $K_{b\bar bW}=2.5$~\cite{FebresCordero:2009xzo} and $K_{t\bar t}=1.8$~\cite{Ahrens:2011px}.
For diphoton ALP decay $a \to \gamma \gamma$, the final states contain a bottom jet, a light jet, and two photons.
The SM backgrounds are
\begin{equation}
pp\to jj\gamma\gamma,\qquad pp\to b\bar b\gamma\gamma\;.
\label{eqn:bkg-aa}
\end{equation}
We also rescale their leading-order cross sections using $K$ factors $K_{jj\gamma\gamma}=1.3$~\cite{Gehrmann:2013bga, Badger:2013ava} and $K_{b\bar b\gamma\gamma}=1.36$~\cite{Fah:2017wlf}.
Unlike the invisible channel, the diphoton channel allows us to cleanly reconstruct the ALP mass from its diphoton decay products.
The two channels therefore provide complementary test cases for the analysis workflow. One features missing momentum, whereas the other contains a visible resonance.

We implement the ALP model using FeynRules~\cite{Alloul:2013bka} and interface the model files with MG5 for event generation.
The generated events are passed to Pythia~8~\cite{Sjostrand:2014zea}  for parton showering and hadronization, followed by Delphes~3~\cite{deFavereau:2013fsa}  for detector simulation.
Jets are reconstructed using the anti-$k_T$ algorithm with radius parameter $R=0.4$.
Starting from these simulated event samples, both humans and \texttt{MLCollider} can apply the pre-selection requirements summarized in Tab.~\ref{tab:pre-selection}.
Both channels require at least one light jet and one bottom-tagged jet.
For the invisible channel, we veto identified electrons and muons to suppress backgrounds from leptonic $W$ decays.
For the diphoton channel, we additionally require at least two photons.

The observables used for classification are listed in Tab.~\ref{tab:observables}.
They describe the object kinematics, angular differences, invariant masses, and overall transverse activity of each event.
Missing transverse energy $\cancel{E}_T$ is a characteristic observable of the invisible signal.
For the diphoton signal, the invariant mass $m_{\gamma\gamma}$ exhibits a resonance near $m_a$.
Additional observables characterize the jet system and its relations with the ALP decay products.
Within each channel, both humans and \texttt{MLCollider} runs use the same pre-selection and observables.

\begin{table*}[t]
    \centering
    \small
    \renewcommand{\arraystretch}{1.5}
    \setlength{\tabcolsep}{10pt}
    \begin{tabular}{l|l}
        \hline \hline
        Channel & \multicolumn{1}{c}{Pre-selection} \\
        \hline
        invisible& $n_j\geq1,\quad n_b\geq1,\quad p_T(j,b)>25~\mathrm{GeV},\quad |\eta(j,b)|<2.5,\quad n_\ell=0$ \\
        \hline
        \multirow{2}{*}{diphoton} & $n_j\geq1,\quad n_b\geq1,\quad p_T(j,b)>25~\mathrm{GeV},\quad |\eta(j,b)|<2.5,\quad n_\gamma\geq2$ \\
        & $ p_T(\gamma)>10~\mathrm{GeV},\quad |\eta(\gamma)|<2.5$ \\
        \hline \hline
    \end{tabular}
\caption{Pre-selection requirements for the invisible and diphoton channels. Here, $n_j$, $n_b$, $n_\ell$, and $n_\gamma$ denote the numbers of light jets, bottom-tagged jets, identified charged leptons ($\ell=e,\mu$), and photons, respectively.
The quantities $p_T$ and $\eta$ respectively denote transverse momentum and pseudo-rapidity.
The requirement $n_\ell=0$ vetoes events containing identified electrons or muons.}
\label{tab:pre-selection}
\end{table*}

\begin{table*}[t]
    \centering
    \small
    \renewcommand{\arraystretch}{1.3}
    \setlength{\tabcolsep}{8pt}
    \begin{tabular}{lll}
        \hline
        \hline
        Observables & invisible channel  & diphoton channel \\
        \hline
        transverse momenta & $p_T(b),\,p_T(j)$    & $p_T(b),\,p_T(j),\,p_T(\gamma_1),\,p_T(\gamma_2)$ \\
        pseudo-rapidities  & $\eta(b),\,\eta(j)$  & $\eta(b),\,\eta(j),\,\eta(\gamma_1),\,\eta(\gamma_2)$ \\
        azimuthal angles   & $\phi(b),\,\phi(j)$  & $\phi(b),\,\phi(j),\,\phi(\gamma_1),\,\phi(\gamma_2)$ \\
        difference of angular observables & $\Delta\eta_{bj},\,\Delta\phi_{bj},\,\Delta R_{bj}$ & $\Delta\eta_{rs},\,\Delta\phi_{rs},\,\Delta R_{rs}$ \\
        invariant masses   & $m_{bj}$             & $m_{bj},\,m_{\gamma\gamma}$ \\
        missing transverse energy & $\cancel{E_T}$  & $\cancel{E_T}$\\
        scalar transverse momentum sum  & $H_T=p_T(b)+p_T(j)$  & $H_T=p_T(b)+p_T(j)+p_T(\gamma_1)+p_T(\gamma_2)$ \\
        \hline
        \hline
    \end{tabular}
\caption{Kinematic observables used as classifier inputs in the invisible and diphoton channels.
Here, $b$ and $j$ denote the selected bottom-tagged jet and light jet, respectively. For the diphoton channel, $(r,s)$ runs over all distinct pairs formed from $\{b,j,\gamma_1,\gamma_2\}$.
The angular distance is defined as $\Delta R_{rs}=\sqrt{(\Delta\eta_{rs})^2+(\Delta\phi_{rs})^2}$.}
\label{tab:observables}
\end{table*}

The signal cross section for each decay channel $X$ ($X=\mathrm{inv.},\,\gamma\gamma$) is given by
\begin{equation}
\sigma_X = \sigma(pp\to b(\bar b)ja)\, \operatorname{BR}(a\to X)\;.
\label{eqn:signal-xsec}
\end{equation}
For either the vector or axial-vector ALP coupling, the ALP production cross section is determined by $(|c_{bd}^{V(A)}|/f_a)^2$.
Because the signal rate is proportional to $(|c_{bd}^{V(A)}|/f_a)^2\,\operatorname{BR}(a\to X)$, we show the projected sensitivity in terms of the parameter combination $|c_{bd}^{V(A)}|/f_a\sqrt{\operatorname{BR}(a\to X)}$.
The expected numbers of signal and background events after selection are
\begin{equation}
N^S_X = \left(\frac{|c_{bd}^{V(A)}|}{f_a}\right)^2~\sigma^{\rm pre}_{pp\to bja}~\, \epsilon^S_X~ \operatorname{BR}(a\to X)~\mathcal{L}\;,~~N^B_X = \sum_{i} K_i\, \sigma_{i,X}^{\mathrm{pre}}\, \epsilon_{i,X}^{B}\, \mathcal{L}\;,
\label{eqn:events}
\end{equation}
where $\sigma^{\mathrm{pre}}_{pp\to bja}$ denotes the signal cross section coefficient after the pre-selection, with $(|c_{bd}^{V(A)}|/f_a)^2$ factored out.
The background cross section $\sigma_{i,X}^{\mathrm{pre}}$ is evaluated at leading order after the corresponding pre-selection, before applying the $K$ factor, where the index $i$ runs over the background processes in Eq.~\eqref{eqn:bkg-inv} or Eq.~\eqref{eqn:bkg-aa}.
The efficiencies $\epsilon^S_X$ and $\epsilon_{i,X}^{B}$, respectively, denote the fractions of pre-selected signal events and events from background process $i$ that pass the classifier score cut in channel $X$. $\mathcal{L}=3~\mathrm{ab}^{-1}$ is the integrated luminosity for the HL-LHC.
For each benchmark mass, we split the pre-selected events of signal and each background process into training (60\%), validation (20\%), and test (20\%) samples using a fixed random seed.
We evaluate the statistical significance using the following formula~\cite{Zyla:2020zbs}
\begin{equation}
\mathcal{S} =\sqrt{ 2\left[(N^S_X+N^B_X)\ln\left(1+\frac{N^S_X}{N^B_X}\right)-N^S_X\right]}\;.
\label{eqn:significance}
\end{equation}
We solve for the corresponding $2\sigma$ exclusion limits of $|c_{bd}^{V(A)}|/f_a\sqrt{\operatorname{BR}(a\to X)}$ at each mass point.
We select the optimal score cut on the validation sample by minimizing this parameter combination, and then fix the cut to evaluate the selection efficiencies and final projected sensitivity on the test sample.
The resulting curves show the projected $2\sigma$ limit as a function of $m_a$, where lower coupling values indicate stronger sensitivity.
With this common physics benchmark defined, we next examine whether different agent-LLM combinations reproduce the same BDT analysis.

\subsection{Cross-agent validation for BDT analysis}
\label{subsec:IV.B}

We first test whether different combinations of coding agents and LLMs can reproduce the prescribed BDT analysis for the invisible and diphoton channels.
The three assistant systems are Codex with GPT-6.2, WorkBuddy with DeepSeek-V4.1, and Trae with Seed-2.2.
We compare their outputs with a manually implemented BDT reference without AI assistance.
Both the human work and the agent runs follow the model benchmark specification in Sec.~\ref{subsec:ALP}.
The comparison therefore concerns reproduction of the present calculation result, rather than exact recovery of every training choice or optimal cut reported in the earlier publication.
All systems are supplied with the same input samples, pre-selection, observable definitions, data splits, BDT configuration, normalization inputs, and significance formula.
Specifically, we train each BDT using XGBoost with maximum depth 10, learning rate 0.01, up to 5000 trees, subsample fraction 0.5, random seed 42, and validation-based early stopping after 50 rounds.
Following the procedure in Sec.~\ref{subsec:ALP}, the BDT score cut is scanned from 0.00 to 1.00 in steps of 0.05 on the validation sample and then fixed for evaluation on the test sample.

We compare the results using three quantities.
First, to evaluate classification performance independently of a specific score cut, we report the test AUC. The test AUC measures overall signal-background separation. The AUC ranges from $0.5$ for random guessing to $1.0$ for perfect separation, with larger values indicating stronger discrimination between signal and background events.
Second, the selected BDT cut determines which events are retained for the subsequent calculation.
Third, the projected $2\sigma$ coupling sensitivity tests the combined effect of classification, event normalization, and the statistical calculation.
Tab.~\ref{tab:human_agent_inv} and Tab.~\ref{tab:human_agent_aa} summarize these quantities at three representative mass benchmarks, $m_a=10$ GeV, $300$ GeV, and $1000$ GeV for invisible channel and diphoton channel, respectively.
For the BDT analysis in both channels, all three agent-LLM combinations yield identical AUC values and select the same optimal cuts as the human work at all 11 mass points that we choose.
Their projected coupling sensitivities agree with the human work very well.

Finally, machine learning classifiers are often regarded as black boxes due to their limited interpretability, whereas Shapley (SHAP) values provide an effective way to understand how each input observable contributes to the classification~\cite{Grojean:2020ech}.
Originating from cooperative game theory~\cite{Shapley:1951}, the Shapley value measures the average marginal contribution of each observable across all subsets of input variables~\cite{Christoph:2023,Alasfar:2022vqw}.
For an individual event, a positive SHAP value means that the observable increases the predicted signal score, whereas a negative value lowers it.
To quantify the importance of each kinematic observable, we average the absolute SHAP values over the test sample and report the leading variable in Tab.~\ref{tab:human_agent_inv} and Tab.~\ref{tab:human_agent_aa}.
Across all BDT runs, missing transverse energy ($\cancel{E}_T$) is the leading variable at all three representative masses in the invisible channel. The diphoton invariant mass $m_{\gamma\gamma}$ plays as the leading variable in the diphoton channel.
Once the SHAP calculation rules and selected event sample are fixed, the same algorithm yields identical SHAP values.

\begin{table*}[t]
\centering
\small
\renewcommand{\arraystretch}{1.12}
\setlength{\tabcolsep}{3pt}
\begin{tabular}{@{}ccccccl@{}}
\hline\hline
$m_a[\mathrm{GeV}]$
& Classifier
& Analysis
& Test AUC
& Score cut
& {\scriptsize
   \begin{tabular}[c]{@{}c@{}}
       $|c_{bd}^{V(A)}|/f_a\sqrt{\operatorname{BR}(a\to {\rm inv.})}$ \\[2pt]
       $[\mathrm{GeV}^{-1}]$
   \end{tabular}}
& SHAP variable \\
\hline
\multirow{6}{*}{10}
& \multirow{4}{*}{BDT}
& Human work & 0.766 & 0.25 & $3.688\times10^{-4}$ & $\cancel{E}_T$ [0.292] \\
& & Codex [GPT-6.2] & 0.766 & 0.25 & $3.688\times10^{-4}$ & $\cancel{E}_T$ [0.292] \\
& & WorkBuddy [DeepSeek-V4.1] & 0.766 & 0.25 & $3.688\times10^{-4}$ & $\cancel{E}_T$ [0.292] \\
& & Trae [Seed-2.2] & 0.766 & 0.25 & $3.688\times10^{-4}$ & $\cancel{E}_T$ [0.292] \\
\cline{2-7}
& DNN & Codex [GPT-6.2] & 0.772 & 0.25 & $3.654\times10^{-4}$ & $\cancel{E}_T$ [0.501] \\
& RF  & Codex [GPT-6.2] & 0.761 & 0.25 & $3.614\times10^{-4}$ & $\cancel{E}_T$ [0.035] \\
\hline
\hline
\multirow{6}{*}{300}
& \multirow{4}{*}{BDT}
& Human work & 0.691 & 0.15 & $4.320\times10^{-3}$ & $\cancel{E}_T$ [0.237] \\
& & Codex [GPT-6.2] & 0.691 & 0.15 & $4.320\times10^{-3}$ & $\cancel{E}_T$ [0.237] \\
& & WorkBuddy [DeepSeek-V4.1] & 0.691 & 0.15 & $4.320\times10^{-3}$ & $\cancel{E}_T$ [0.237] \\
& & Trae [Seed-2.2] & 0.691 & 0.15 & $4.320\times10^{-3}$ & $\cancel{E}_T$ [0.237] \\
\cline{2-7}
& DNN & Codex [GPT-6.2] & 0.691 & 0.15 & $4.311\times10^{-3}$ & $\cancel{E}_T$ [0.349] \\
& RF  & Codex [GPT-6.2] & 0.681 & 0.15 & $4.392\times10^{-3}$ & $\cancel{E}_T$ [0.050] \\
\hline
\hline
\multirow{6}{*}{1000}
& \multirow{4}{*}{BDT}
& Human work & 0.849 & 0.90 & $2.033\times10^{-2}$ & $\cancel{E}_T$ [0.575] \\
& & Codex [GPT-6.2] & 0.849 & 0.90 & $2.033\times10^{-2}$ & $\cancel{E}_T$ [0.575] \\
& & WorkBuddy [DeepSeek-V4.1] & 0.849 & 0.90 & $2.033\times10^{-2}$ & $\cancel{E}_T$ [0.575] \\
& & Trae [Seed-2.2] & 0.849 & 0.90 & $2.033\times10^{-2}$ & $\cancel{E}_T$ [0.575] \\
\cline{2-7}
& DNN & Codex [GPT-6.2] & 0.849 & 0.90 & $2.014\times10^{-2}$ & $\cancel{E}_T$ [0.988] \\
& RF  & Codex [GPT-6.2] & 0.840 & 0.80 & $2.115\times10^{-2}$ & $\cancel{E}_T$ [0.117] \\
\hline\hline
\end{tabular}
\caption{Comparison of BDT analyses between the human work and three agent-LLM combinations for the invisible channel at three representative ALP masses, together with additional DNN and RF analyses performed using one of the agent-LLM combinations.
For BDT, the comparison includes the human work, Codex with GPT-6.2, WorkBuddy with DeepSeek-V4.1, and Trae with Seed-2.2.
Two additional classification algorithms, DNN and RF, are considered using Codex with GPT-6.2.
For each mass point, the columns report the AUC evaluated on the test sample, the cut applied to the classifier score, and the projected $2\sigma$ sensitivity to $|c_{bd}^{V(A)}|/f_a\sqrt{\operatorname{BR}(a\to\mathrm{inv.})}$.
The last column reports the variable with the largest mean absolute SHAP value evaluated on the test sample, with that value given in brackets.}
\label{tab:human_agent_inv}
\end{table*}

\begin{table*}[t]
\centering
\small
\renewcommand{\arraystretch}{1.12}
\setlength{\tabcolsep}{3pt}
\begin{tabular}{@{}ccccccl@{}}
\hline\hline
$m_a[\mathrm{GeV}]$
& Classifier
& Analysis
& Test AUC
& Score cut
& {\scriptsize
   \begin{tabular}[c]{@{}c@{}}
       $|c_{bd}^{V(A)}|/f_a\sqrt{\operatorname{BR}(a\to\gamma\gamma)}$ \\[2pt]
       $[\mathrm{GeV}^{-1}]$
   \end{tabular}}
& SHAP variable \\
\hline
\multirow{6}{*}{10}
& \multirow{4}{*}{BDT}
& Human work & 0.992 & 0.95 & $4.260\times10^{-5}$ & $m_{\gamma\gamma}$ [1.83] \\
& & Codex [GPT-6.2] & 0.992 & 0.95 & $4.260\times10^{-5}$ & $m_{\gamma\gamma}$ [1.83] \\
& & WorkBuddy [DeepSeek-V4.1] & 0.992 & 0.95 & $4.260\times10^{-5}$ & $m_{\gamma\gamma}$ [1.83] \\
& & Trae [Seed-2.2] & 0.992 & 0.95 & $4.260\times10^{-5}$ & $m_{\gamma\gamma}$ [1.83] \\
\cline{2-7}
& DNN & Codex [GPT-6.2] & 0.991 & 0.95 & $4.596\times10^{-5}$ & $m_{\gamma\gamma}$ [4.40] \\
& RF  & Codex [GPT-6.2] & 0.991 & 0.95 & $3.956\times10^{-5}$ & $m_{\gamma\gamma}$ [0.36] \\
\hline
\hline
\multirow{6}{*}{300}
& \multirow{4}{*}{BDT}
& Human work & 0.999 & 0.95 & $3.799\times10^{-4}$ & $m_{\gamma\gamma}$ [2.13] \\
& & Codex [GPT-6.2] & 0.999 & 0.95 & $3.799\times10^{-4}$ & $m_{\gamma\gamma}$ [2.13] \\
& & WorkBuddy [DeepSeek-V4.1] & 0.999 & 0.95 & $3.799\times10^{-4}$ & $m_{\gamma\gamma}$ [2.13] \\
& & Trae [Seed-2.2] & 0.999 & 0.95 & $3.799\times10^{-4}$ & $m_{\gamma\gamma}$ [2.13] \\
\cline{2-7}
& DNN & Codex [GPT-6.2] & 0.996 & 0.95 & $5.486\times10^{-4}$ & $m_{\gamma\gamma}$ [3.75] \\
& RF  & Codex [GPT-6.2] & 0.998 & 0.95 & $3.391\times10^{-4}$ & $m_{\gamma\gamma}$ [0.36] \\
\hline
\hline
\multirow{6}{*}{1000}
& \multirow{4}{*}{BDT}
& Human work & 0.999 & 0.95 & $2.528\times10^{-3}$ & $m_{\gamma\gamma}$ [2.19] \\
& & Codex [GPT-6.2] & 0.999 & 0.95 & $2.528\times10^{-3}$ & $m_{\gamma\gamma}$ [2.19] \\
& & WorkBuddy [DeepSeek-V4.1] & 0.999 & 0.95 & $2.528\times10^{-3}$ & $m_{\gamma\gamma}$ [2.19] \\
& & Trae [Seed-2.2] & 0.999 & 0.95 & $2.528\times10^{-3}$ & $m_{\gamma\gamma}$ [2.19] \\
\cline{2-7}
& DNN & Codex [GPT-6.2] & 0.999 & 0.95 & $2.529\times10^{-3}$ & $p_T(\gamma_1)$ [2.13] \\
& RF  & Codex [GPT-6.2] & 0.999 & 0.90 & $2.363\times10^{-3}$ & $m_{\gamma\gamma}$ [0.25] \\
\hline\hline
\end{tabular}
\caption{Comparison of BDT analyses between the human work and three agent-LLM combinations for the diphoton channel at three representative ALP masses, together with additional DNN and RF analyses performed using an agent.
For BDT, the comparison includes the human work, Codex with GPT-6.2, WorkBuddy with DeepSeek-V4.1, and Trae with Seed-2.2.
Two additional classification algorithms, DNN and RF, are considered using Codex with GPT-6.2.
For each mass point, the columns report the AUC evaluated on the test sample, the cut applied to the classifier score, and the projected $2\sigma$ sensitivity to $|c_{bd}^{V(A)}|/f_a\sqrt{\operatorname{BR}(a\to\gamma\gamma)}$.
The last column reports the variable with the largest mean absolute SHAP value evaluated on the test sample, with that value given in brackets.
}
\label{tab:human_agent_aa}
\end{table*}

\begin{figure*}[t]
\centering
\begingroup
\setlength{\tabcolsep}{3pt}
\renewcommand{\arraystretch}{1.05}

\begin{tabular}{c@{\hspace{4pt}}cccc}
& \textbf{\shortstack{Human work}}
& \textbf{\shortstack{Codex\\(GPT-6.2)}}
& \textbf{\shortstack{WorkBuddy\\(DeepSeek-V4.1)}}
& \textbf{\shortstack{Trae\\(Seed-2.2)}}
\\[4pt]

\rotatebox{90}{$m_a=10~\mathrm{GeV}$} & \includegraphics[width=0.228\textwidth]{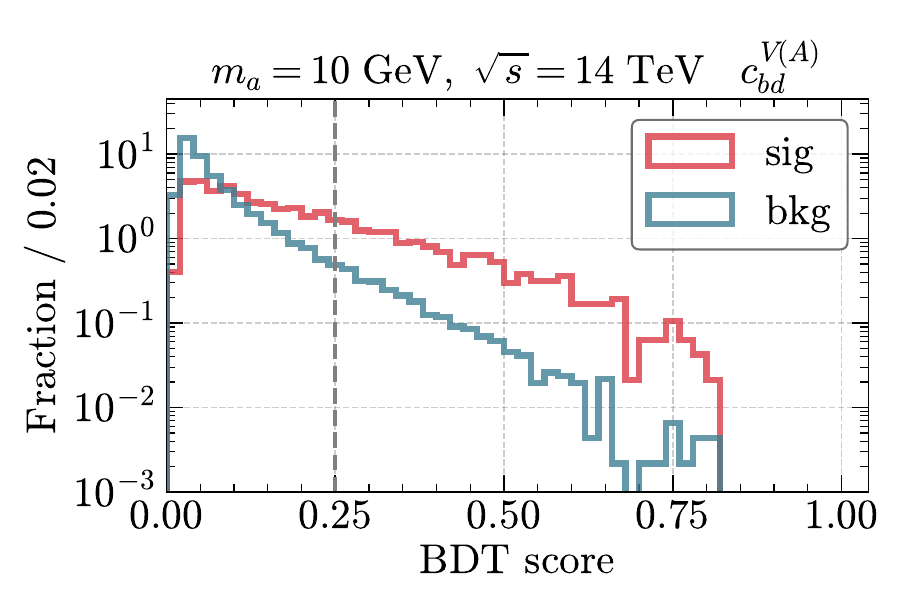} & \includegraphics[width=0.228\textwidth]{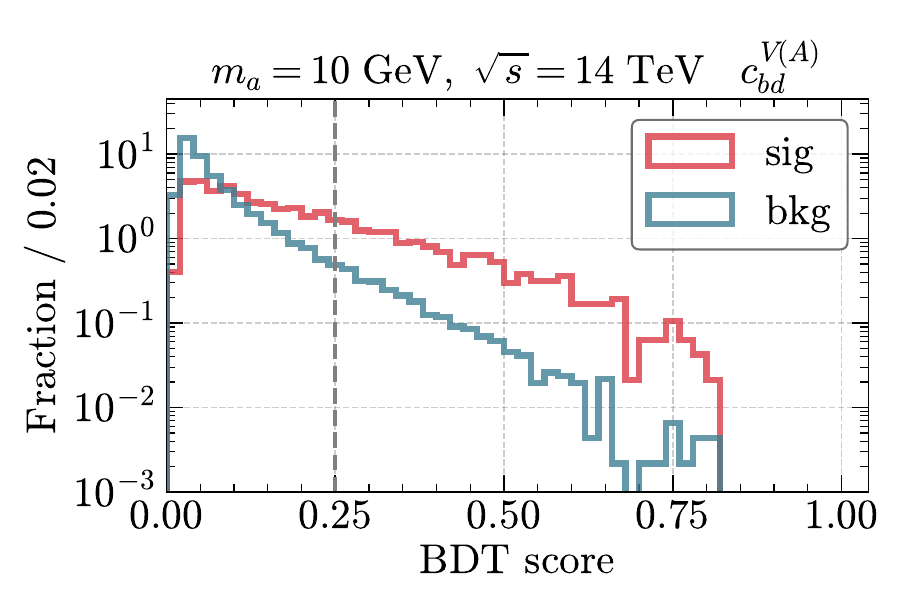} & \includegraphics[width=0.228\textwidth]{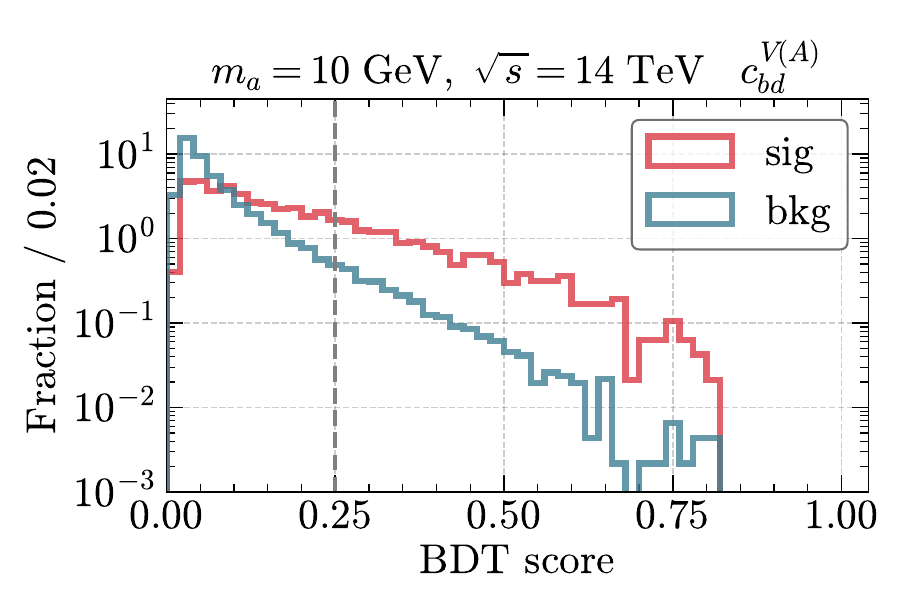} & \includegraphics[width=0.228\textwidth]{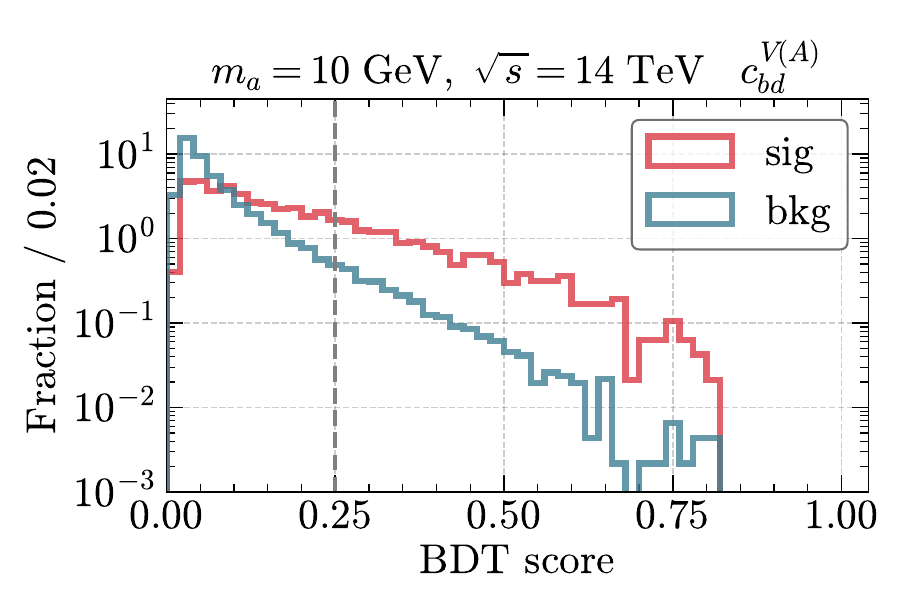}
\\[-1pt]

\rotatebox{90}{$m_a=300~\mathrm{GeV}$} & \includegraphics[width=0.228\textwidth]{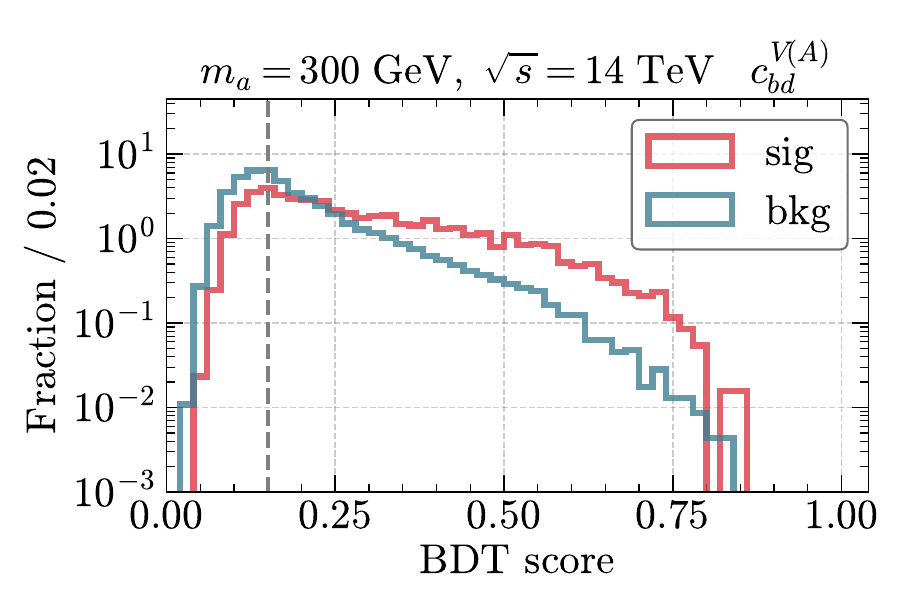} & \includegraphics[width=0.228\textwidth]{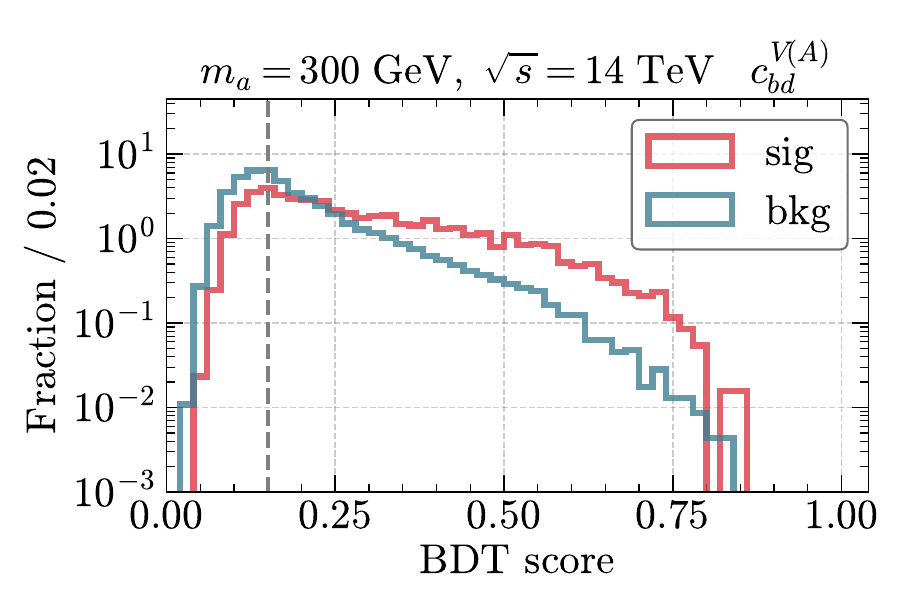} & \includegraphics[width=0.228\textwidth]{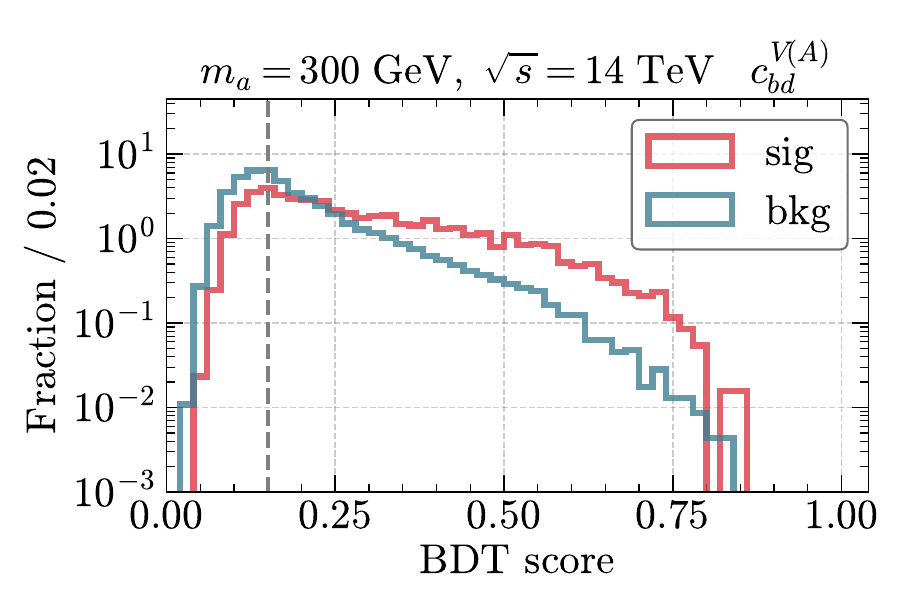} & \includegraphics[width=0.228\textwidth]{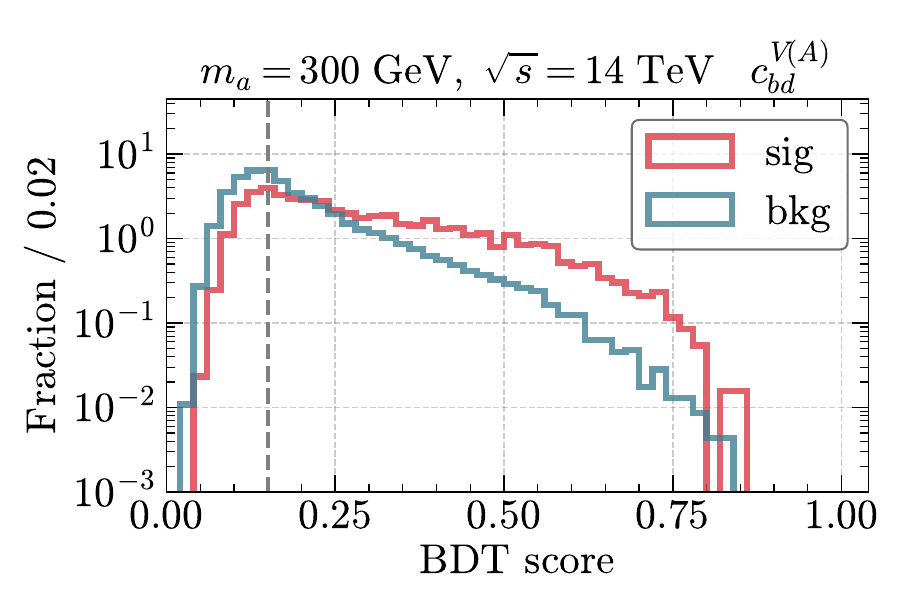}
\\[-1pt]

\rotatebox{90}{$m_a=1000~\mathrm{GeV}$} & \includegraphics[width=0.228\textwidth]{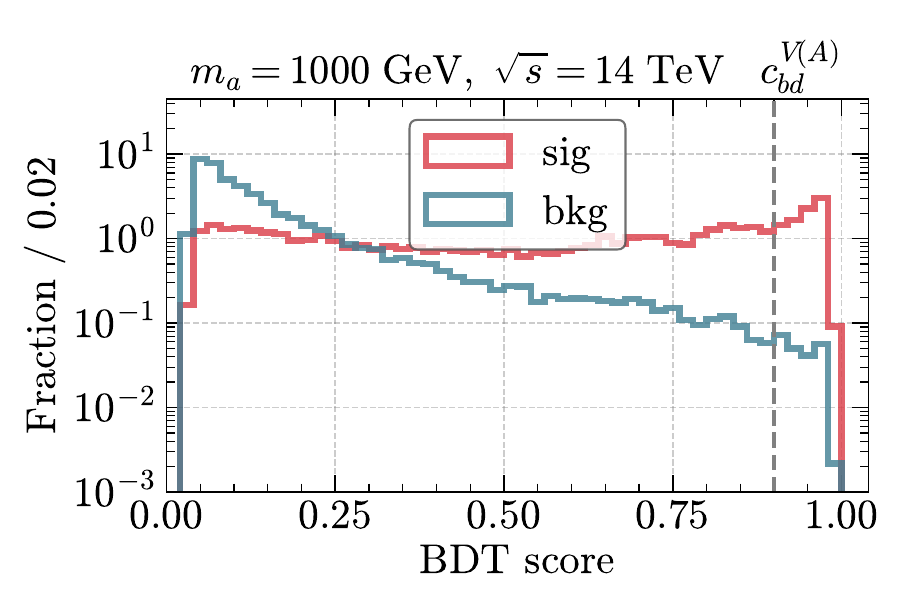} & \includegraphics[width=0.228\textwidth]{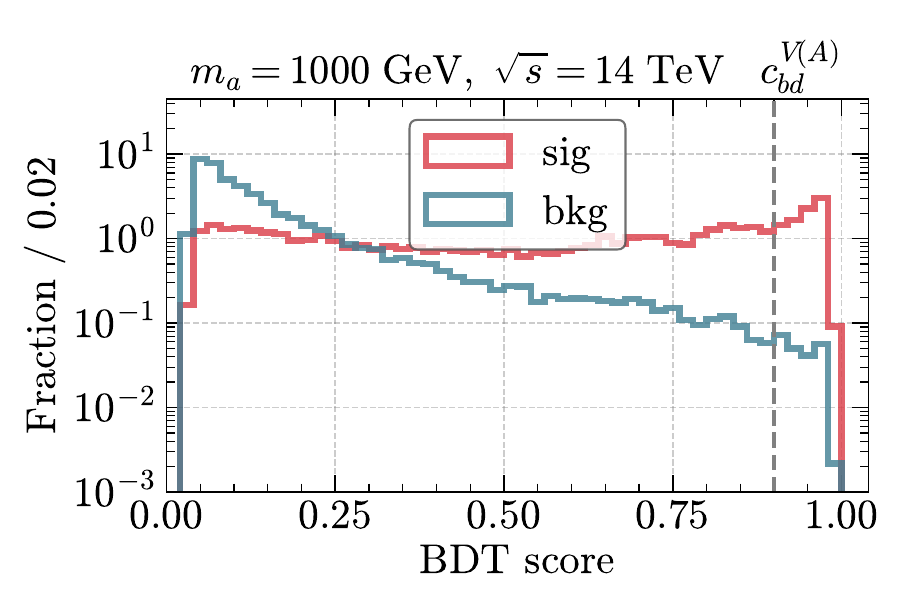} & \includegraphics[width=0.228\textwidth]{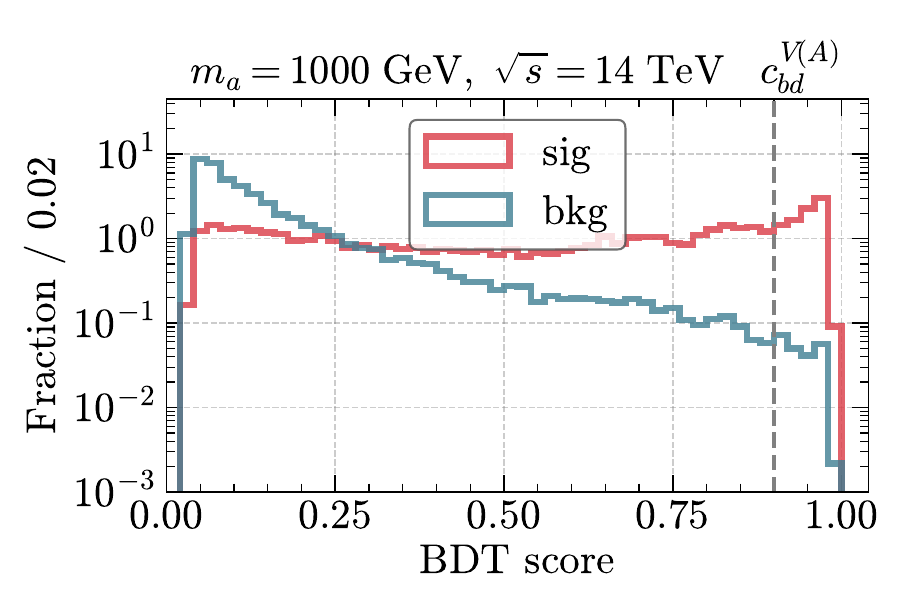} & \includegraphics[width=0.228\textwidth]{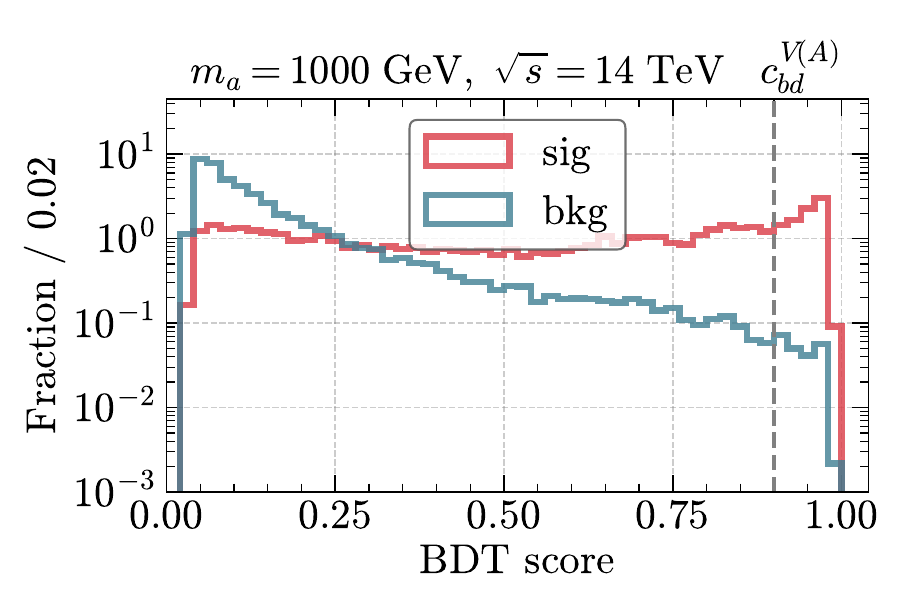}
\\
\end{tabular}
\endgroup

\caption{Normalized signal and background BDT-score distributions on the held-out test samples for the invisible channel, $pp\to b(\bar{b}) ja$ with $a\to {\rm inv.}$.
The figures in different columns compare the human work result (the 1st column) with the independently implemented analyses using Codex with GPT-6.2 (the 2nd column), WorkBuddy with DeepSeek-V4.1 (the 3rd column), and Trae with Seed-2.2 (the 4th column). The three rows correspond to $m_a=10$ GeV (top), $300$ GeV (middle), and $1000$ GeV (bottom).
The vertical dashed line in each panel denotes the BDT-score threshold selected by the corresponding implementation.
}
\label{fig:BDT-inv}
\end{figure*}

\begin{figure*}[t]
\centering
\begingroup
\setlength{\tabcolsep}{3pt}
\renewcommand{\arraystretch}{1.05}

\begin{tabular}{c@{\hspace{4pt}}cccc}
& \textbf{\shortstack{Human work}}
& \textbf{\shortstack{Codex\\(GPT-6.2)}}
& \textbf{\shortstack{WorkBuddy\\(DeepSeek-V4.1)}}
& \textbf{\shortstack{Trae\\(Seed-2.2)}}
\\[4pt]

\rotatebox{90}{$m_a=10~\mathrm{GeV}$} & \includegraphics[width=0.215\textwidth]{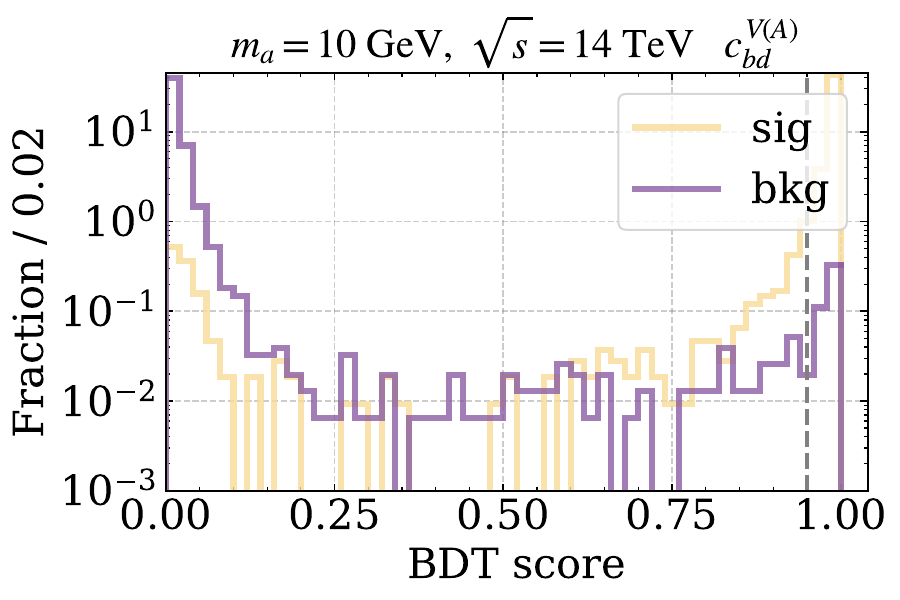} & \includegraphics[width=0.215\textwidth]{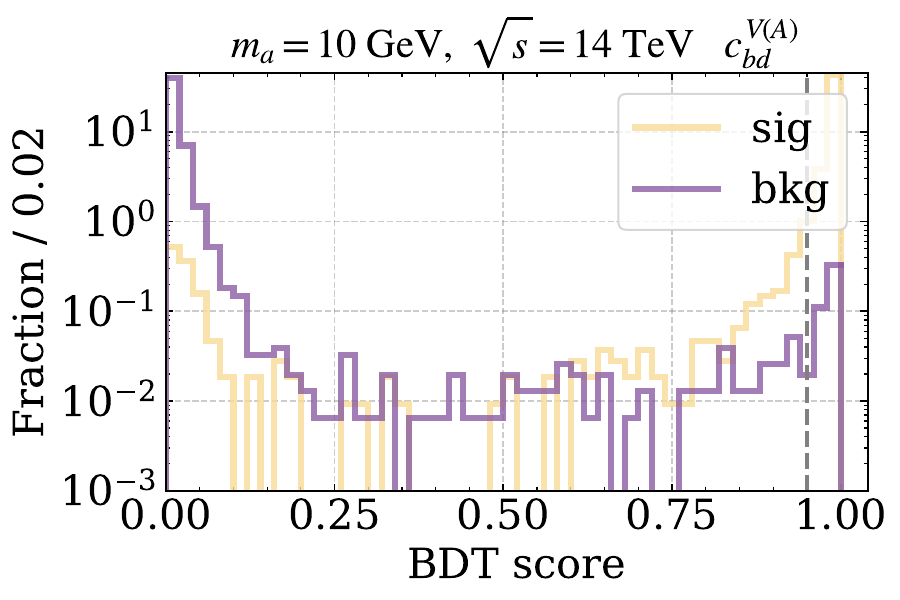} & \includegraphics[width=0.215\textwidth]{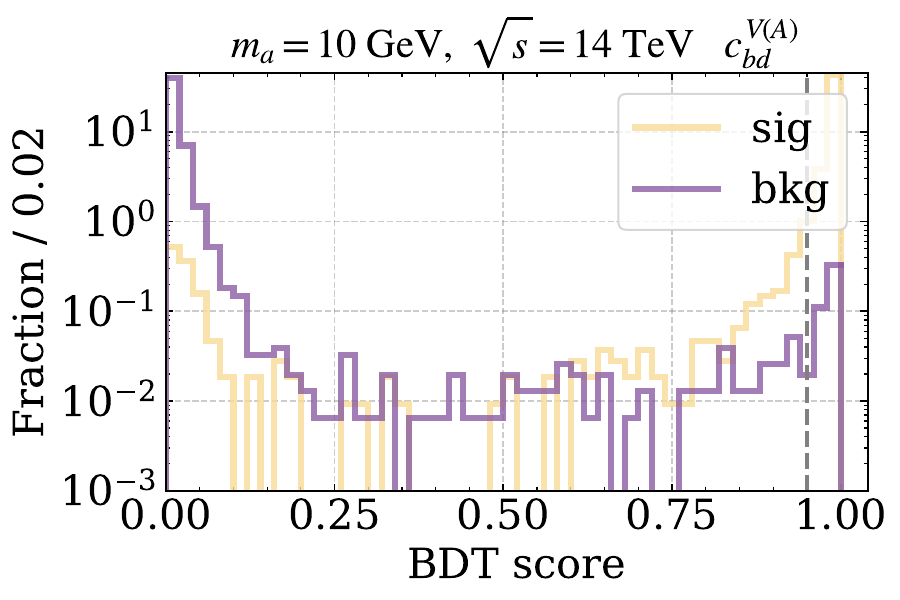} &
\includegraphics[width=0.215\textwidth]{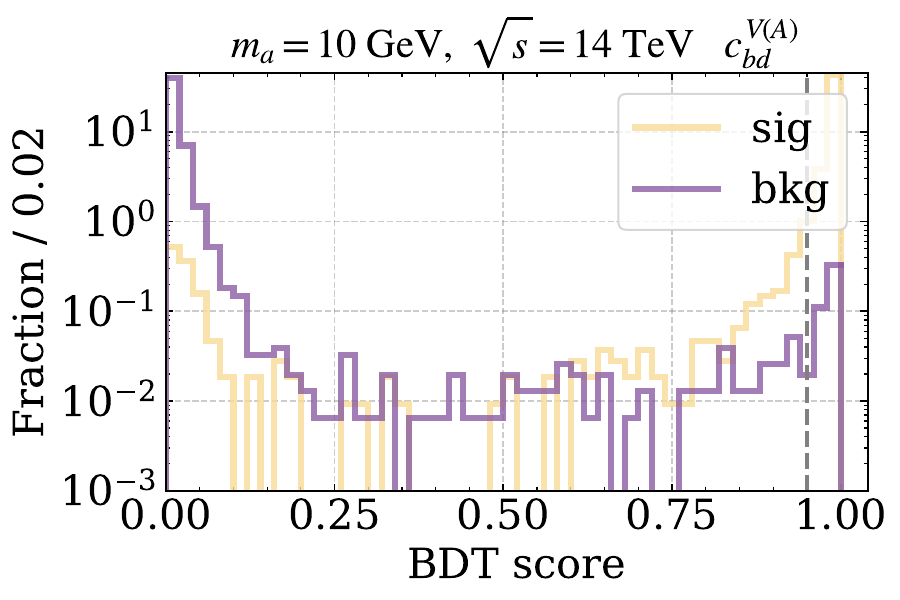}
\\[-1pt]

\rotatebox{90}{$m_a=300~\mathrm{GeV}$} & \includegraphics[width=0.215\textwidth]{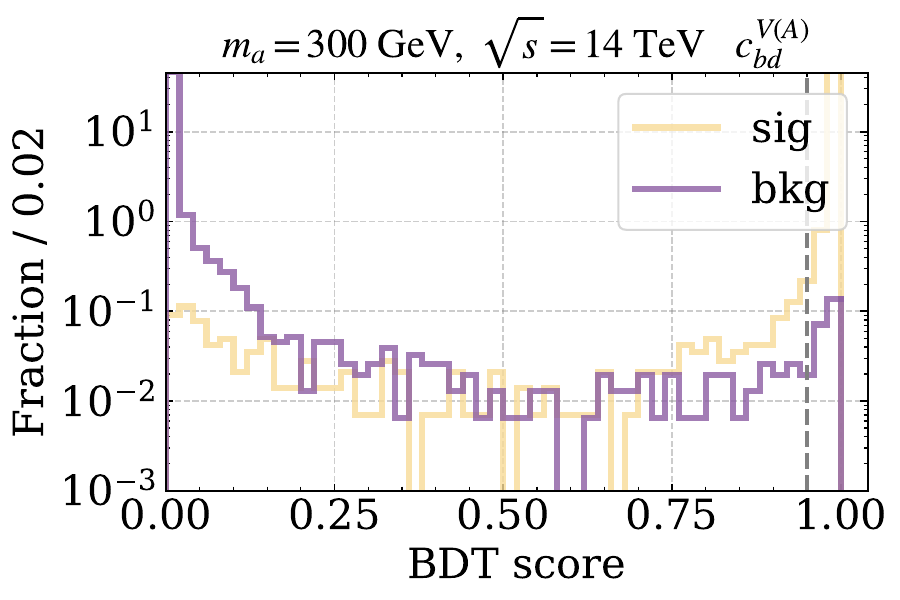} & \includegraphics[width=0.215\textwidth]{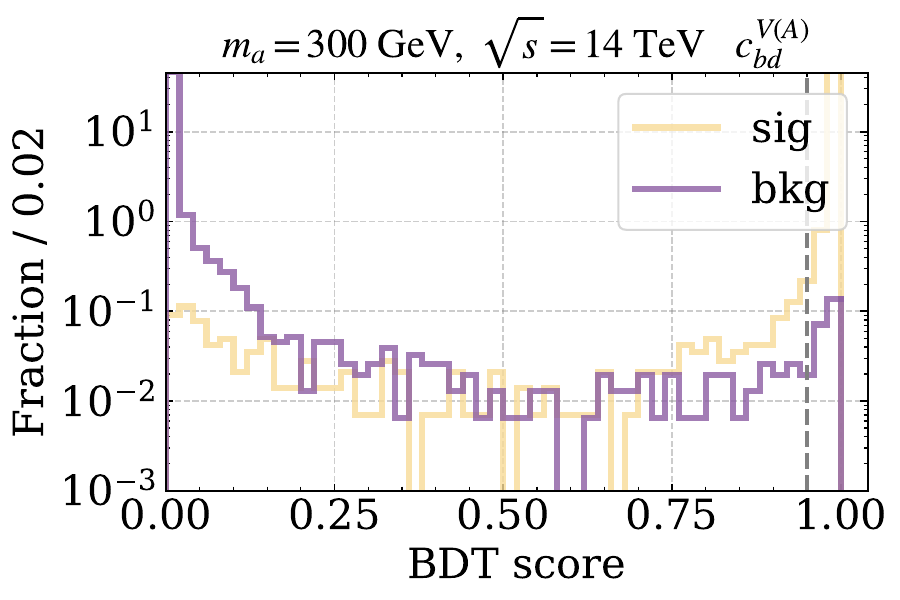} & \includegraphics[width=0.215\textwidth]{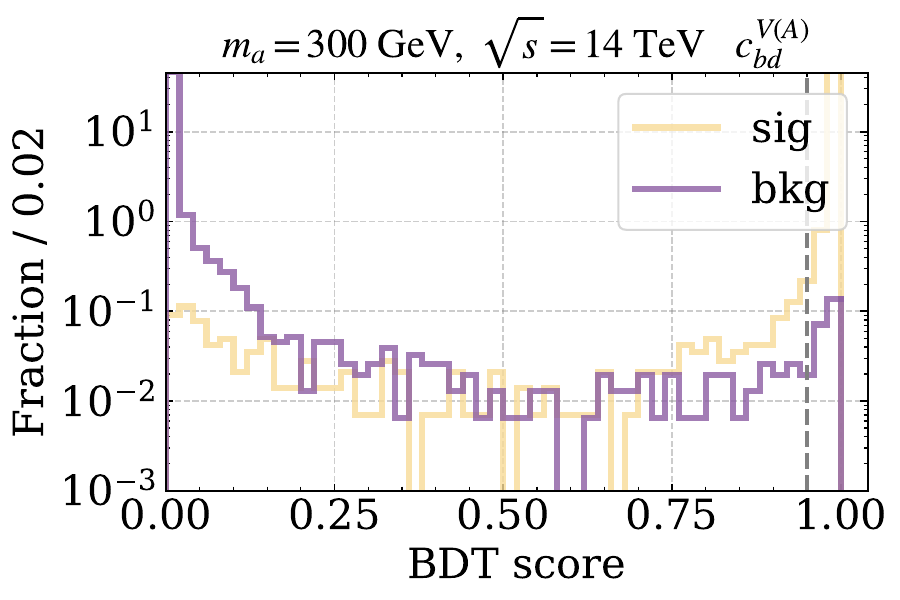} &
\includegraphics[width=0.215\textwidth]{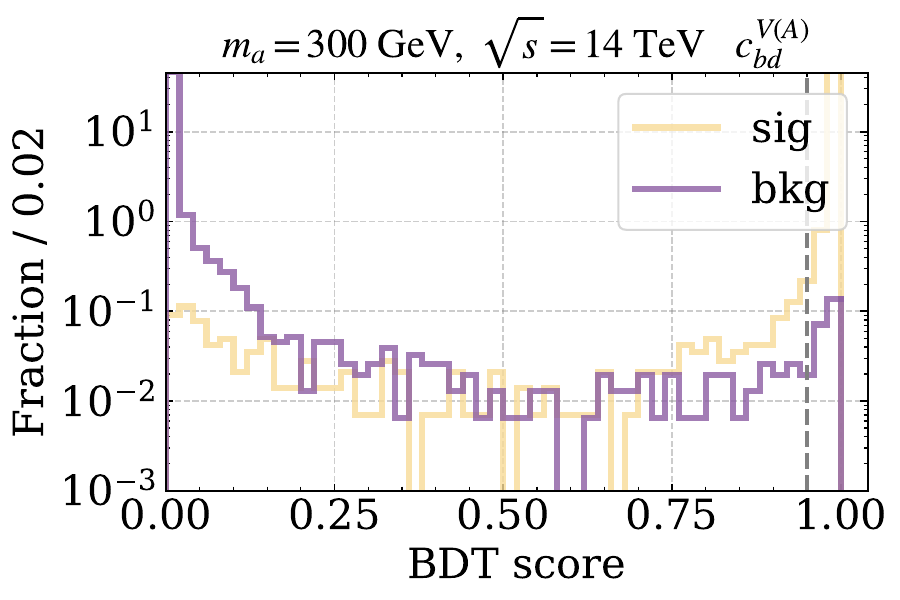}
\\[-1pt]

\rotatebox{90}{$m_a=1000~\mathrm{GeV}$} & \includegraphics[width=0.215\textwidth]{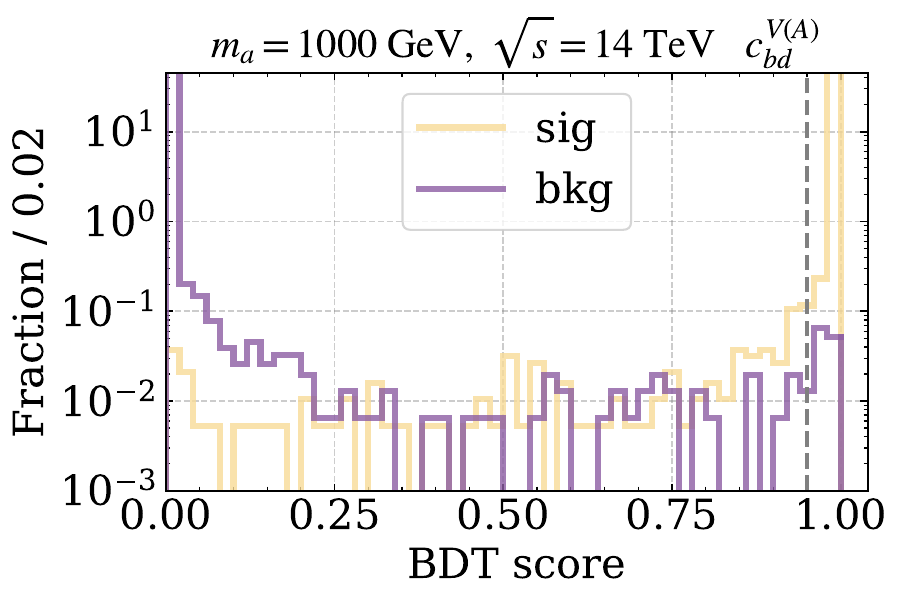} & \includegraphics[width=0.215\textwidth]{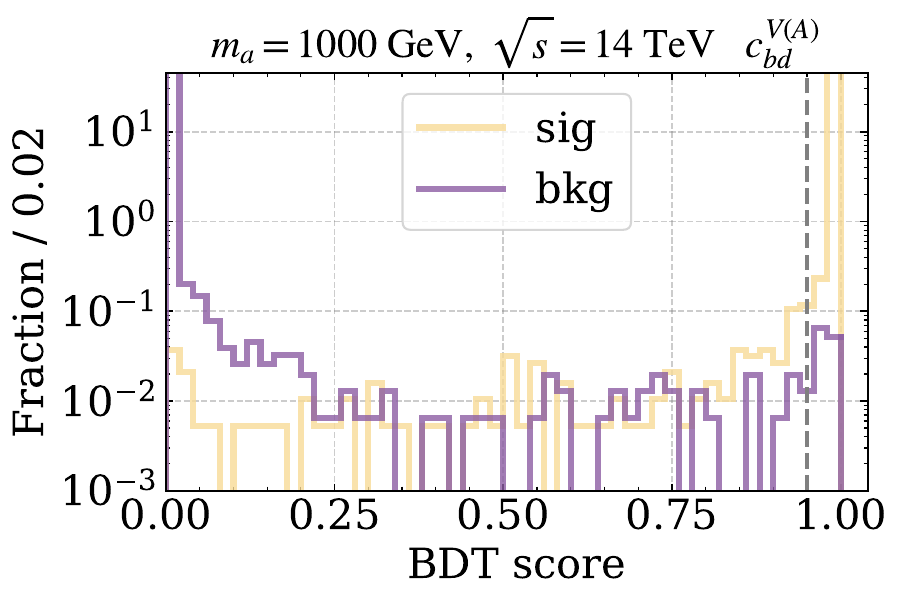} & \includegraphics[width=0.215\textwidth]{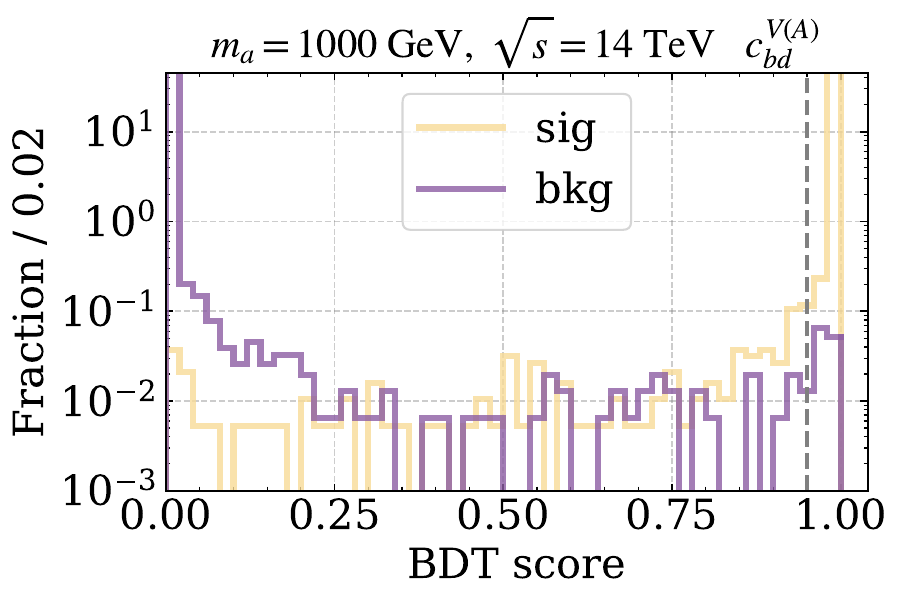} &
\includegraphics[width=0.215\textwidth]{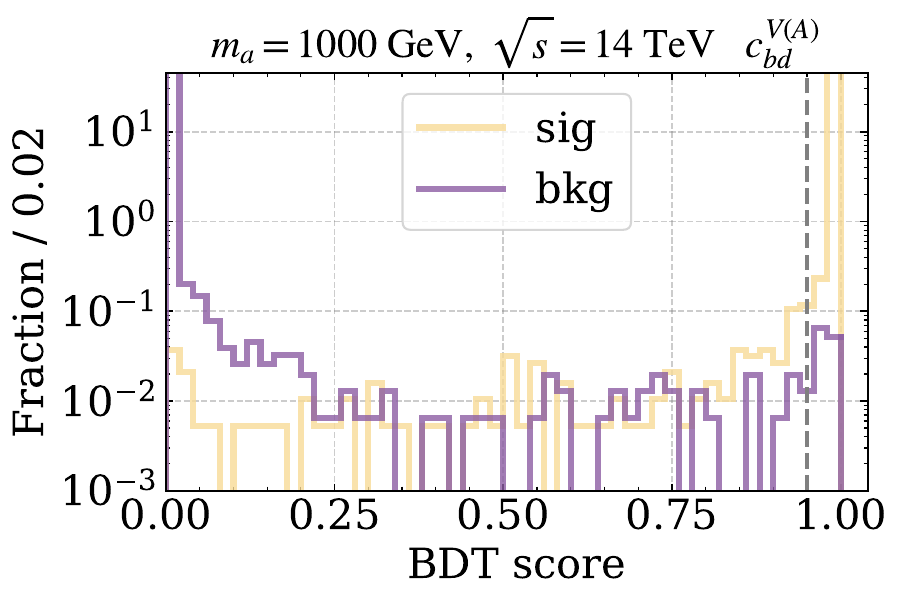}
\\

\end{tabular}
\endgroup

\caption{Normalized signal and background BDT-score distributions on the held-out test samples for the diphoton channel, $pp\to b(\bar{b}) ja$ with $a\to\gamma\gamma$.
The figures in different columns compare the human work result (the 1st column) with the independently implemented analyses using Codex with GPT-6.2 (the 2nd column), WorkBuddy with DeepSeek-V4.1 (the 3rd column), and Trae with Seed-2.2 (the 4th column). The three rows correspond to $m_a=10$ GeV (top), $300$ GeV (middle), and $1000$ GeV (bottom).
The vertical dashed line in each panel denotes the BDT-score threshold selected by the corresponding implementation.
}
\label{fig:BDT-aa}
\end{figure*}

\begin{figure*}[t]
\centering
\includegraphics[width=0.48\textwidth]{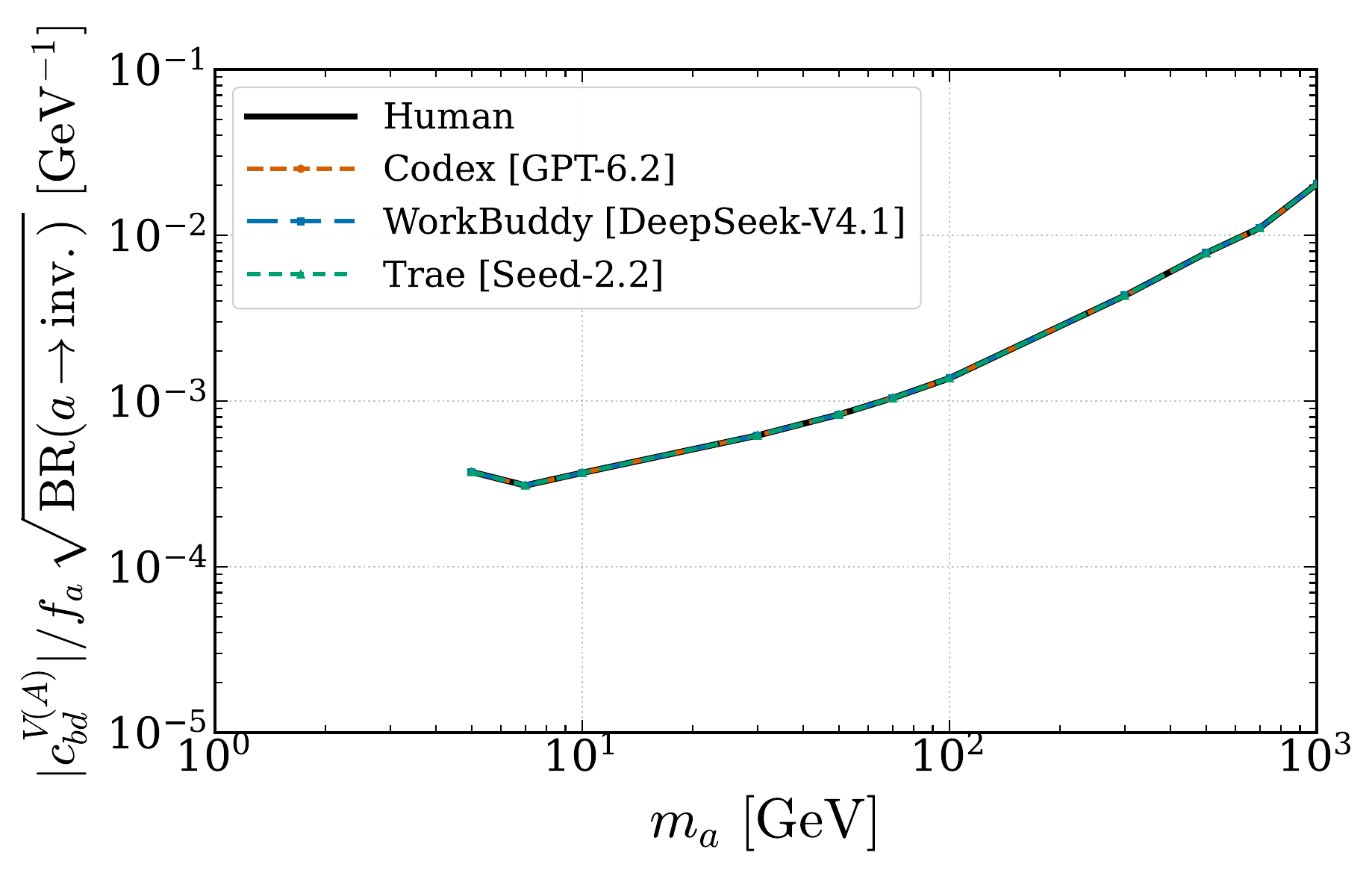}
\includegraphics[width=0.48\textwidth]{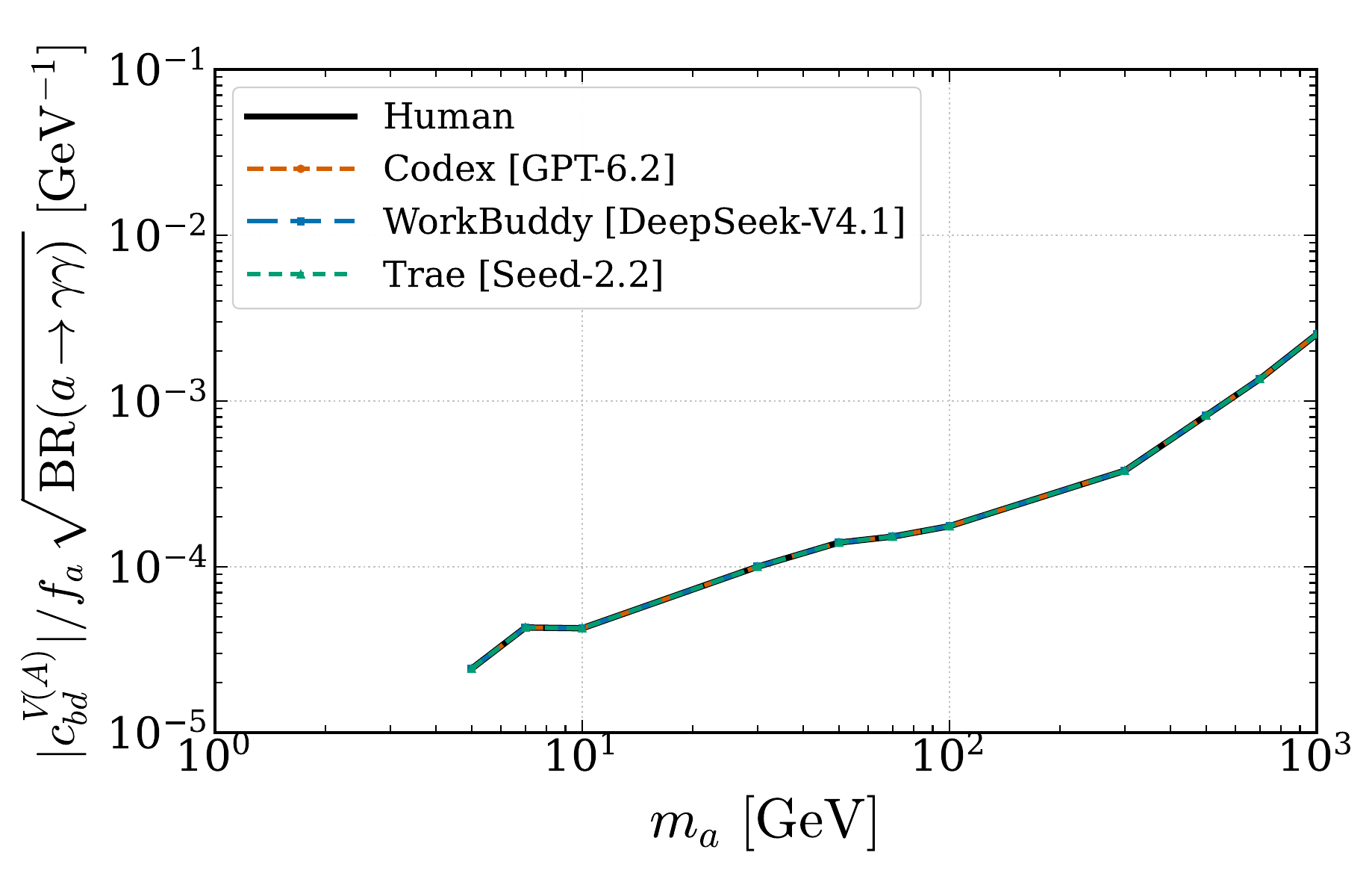}
\caption{BDT-based $2\sigma$ sensitivity of HL-LHC to ALP parameter $|c_{bd}^{V(A)}|/f_a\,\sqrt{\mathrm{BR}(a\to\mathrm{inv.})}$ for invisible channel (left panel) and $|c_{bd}^{V(A)}|/f_a\,\sqrt{\mathrm{BR}(a\to\gamma\gamma)}$ for diphoton channel (right panel), as a function of ALP mass.
The black solid curve denotes the human work result, while the colored dashed curves show the independently reproduced results from Codex with GPT-6.2 (orange), WorkBuddy with DeepSeek-V4.1 (blue), and Trae
with Seed-2.2 (green).
}
\label{fig:coupling-BDT}
\end{figure*}

Fig.~\ref{fig:BDT-inv} and Fig.~\ref{fig:BDT-aa} compare the normalized BDT score distributions on the test samples at the same three ALP masses.
Producing these plots is an explicit requirement in the initial prompts supplied to the agents.
We include the plotting code in the executable Jupyter notebook so that users can inspect and regenerate the figures.
The initial prompts also specify the histogram normalization, binning, and plotting conventions, since different choices can change the appearance of the score distributions.
All agent-LLM combinations receive the same plotting requirements, allowing the resulting distributions and selected BDT cuts to be compared consistently.
Fig.~\ref{fig:coupling-BDT} summarizes the BDT-based $2\sigma$ sensitivity of HL-LHC to ALP parameters for invisible channel (left panel) and for diphoton channel (right panel), as a function of ALP mass.
The agent-assisted results closely overlap with the human work result, consistent with the numerical comparisons above.

Taken together, the reported quantities show that the three tested agent–LLM combinations numerically reproduce the BDT analysis.
For the same event samples, a more detailed specification of the analysis settings and manual implementation choices would help the agents to follow the intended procedure more closely and reproduce the human work results more accurately.
We next keep a fixed agent-LLM combination and examine whether the agent can also reproduce the corresponding manual analyses using different classification algorithms.

\subsection{Classifier dependence within a chosen agent}
\label{subsec:IV.C}

We investigate how the projected physics sensitivity depends on the choice of classifier while keeping the agent-LLM combination fixed.
Using Codex with GPT-6.2, we compare the BDT results with those obtained using a DNN and an RF.
All three classifiers follow the physics benchmark defined in Sec.~\ref{subsec:ALP}, using the same input samples, pre-selection, observables, normalization inputs, and significance formula.
They also use the same procedure to divide events into training, validation, and test samples, and each classifier is trained separately at each ALP mass point.
We retain the BDT setup described in Sec.~\ref{subsec:IV.B}, while the DNN and RF configurations are specified in their respective analysis prompts for each channel, as detailed below.

For the DNN, we implement a fully connected neural network in PyTorch and train a new model on the CPU with random seed 42 at each ALP mass.
Compared with tree based classifiers, DNNs are generally more sensitive to the relative scales of the input observables.
We therefore standardize each observable using its mean and standard deviation calculated from the training sample and apply the same transformation to the validation and test samples.
A final sigmoid layer converts the network output into a signal score between $0$ and $1$.
For the invisible channel, the network has two hidden layers with 128 and 64 neurons, respectively.
Each hidden layer uses a ReLU activation and 20\% of its output is randomly dropped during training to reduce overfitting.
It is trained for 50 epochs with the Adam optimizer (learning rate $10^{-3}$), binary cross-entropy loss, and a batch size of 64.
For the diphoton channel, the corresponding YAML analysis card specifies a slightly deeper network with adapted preprocessing and training settings to better resolve $m_{\gamma\gamma}$.

At each ALP mass point, we use scikit-learn to train an RF classifier with Gini impurity as the splitting criterion and a random seed of 42.
Each tree is trained on a bootstrap sample drawn with replacement from the training events, and the final signal score is the average of the signal probabilities predicted by all trees.
For the invisible channel, we use 300 trees with a maximum depth of 5, requiring at least two events to split a node and at least one event per leaf.
At each split, the tree considers a random subset of observables whose size is the square root of the number of input observables.
For the diphoton channel, to resolve the narrow $m_{\gamma\gamma}$ resonance among 34 observables while controlling overfitting, we use 96 trees with a maximum depth of 16, a minimum leaf size of 16, and half of the input observables considered at each split.

For each classifier, the optimal score cut is selected on the validation sample by minimizing the coupling combination required to reach $\mathcal{S}=2$, and is then fixed to evaluate the selection efficiencies and final sensitivity on the test sample.
Tables~\ref{tab:human_agent_inv} and~\ref{tab:human_agent_aa} summarize the test AUC, the optimal score cut, the projected $2\sigma$ sensitivity, and the leading SHAP variable at three representative ALP masses ($m_a=10$, $300$ and $1000~\mathrm{GeV}$) for the invisible and diphoton channels, respectively, while Fig.~\ref{fig:algorithm_comparison} compares the resulting $2\sigma$ coupling sensitivities across the full mass scan.
In the invisible channel (left panel), the BDT, DNN, and RF yield similar sensitivities over most of the mass range, with some differences at low ALP masses.
In the diphoton channel (right panel), all three classifiers exhibit similar overall trends, although the differences in sensitivity are more pronounced at certain mass points.
Even when the classifiers achieve comparable test AUCs, their projected coupling sensitivities can still differ, because the AUC measures overall signal-background separation, whereas the final reach depends on the signal and background efficiencies at the chosen score cut and on the process normalizations.
The optimal score cuts also differ among classifiers because different models produce different score distributions.
In the SHAP analysis, $\cancel{E}_T$ is the leading observable for all three classifiers at all three representative masses in the invisible channel (Tab.~\ref{tab:human_agent_inv}).
In the diphoton channel (Tab.~\ref{tab:human_agent_aa}). The diphoton invariant mass $m_{\gamma\gamma}$ remains the most important observable for both BDT and RF across all three masses, whereas $p_T(\gamma_1)$ becomes the leading observable for DNN at $m_a=1000~\mathrm{GeV}$.
Overall, these results show that \texttt{MLCollider} can perform the full collider analysis with different ML algorithms within a common workflow, with all three classifiers achieving broadly comparable projected coupling sensitivities in both channels.

\begin{figure*}[t]
\centering
\begingroup
\setlength{\tabcolsep}{1.5pt}
\renewcommand{\arraystretch}{1.0}
\newcommand{\rowlab}[1]{\raisebox{-0.5\height}{\rotatebox{90}{#1}}}
\newcommand{\panel}[1]{\raisebox{-0.5\height}{\includegraphics[width=0.315\textwidth]{#1}}}
\begin{tabular}{@{}c@{\hspace{2pt}}ccc@{}}
& \textbf{BDT} & \textbf{DNN} & \textbf{RF} \\[6pt]

\rowlab{$m_a=10~\mathrm{GeV}$} & \panel{BDT-ma10-inv-codex.pdf} & \panel{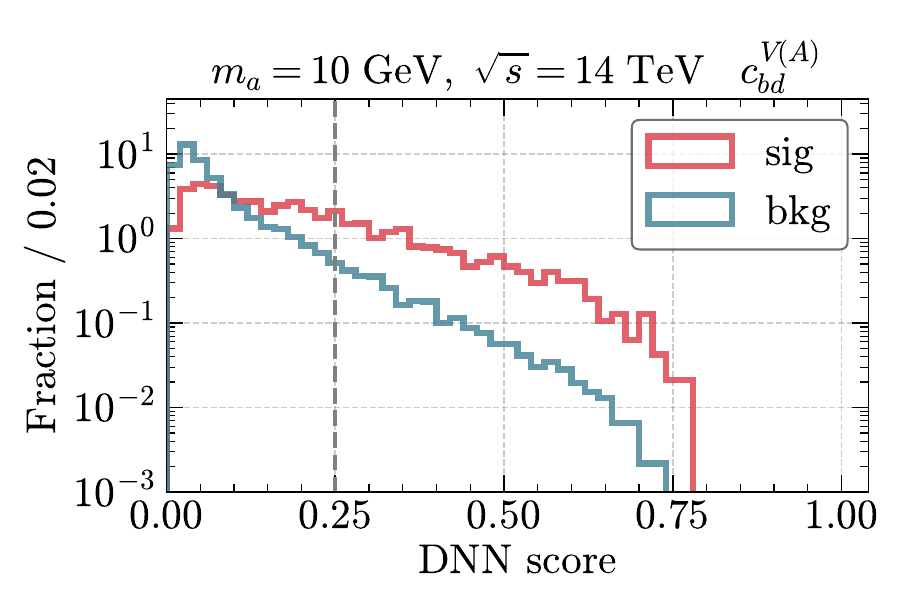} & \panel{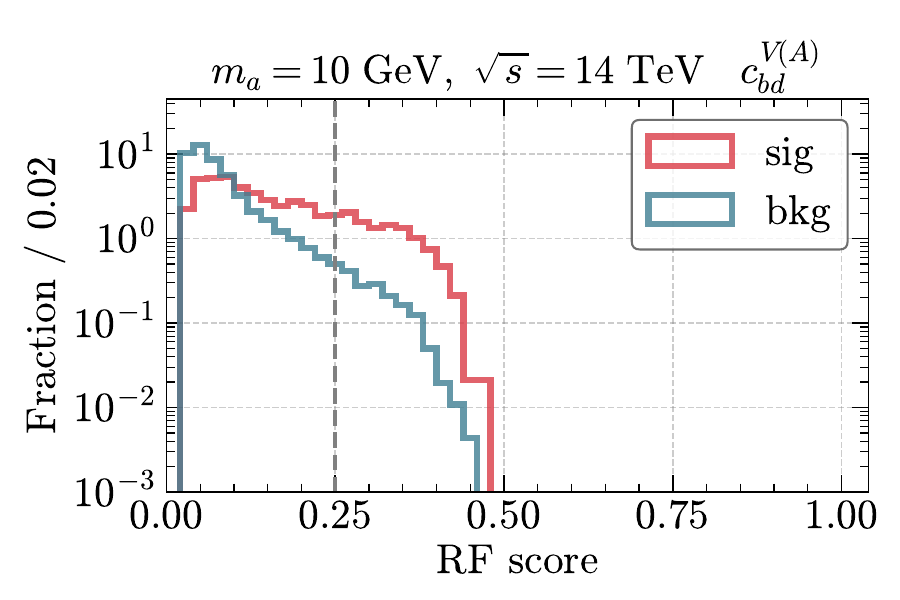} \\[2pt]

\rowlab{$m_a=1000~\mathrm{GeV}$} & \panel{BDT-ma1000-inv-codex.pdf} & \panel{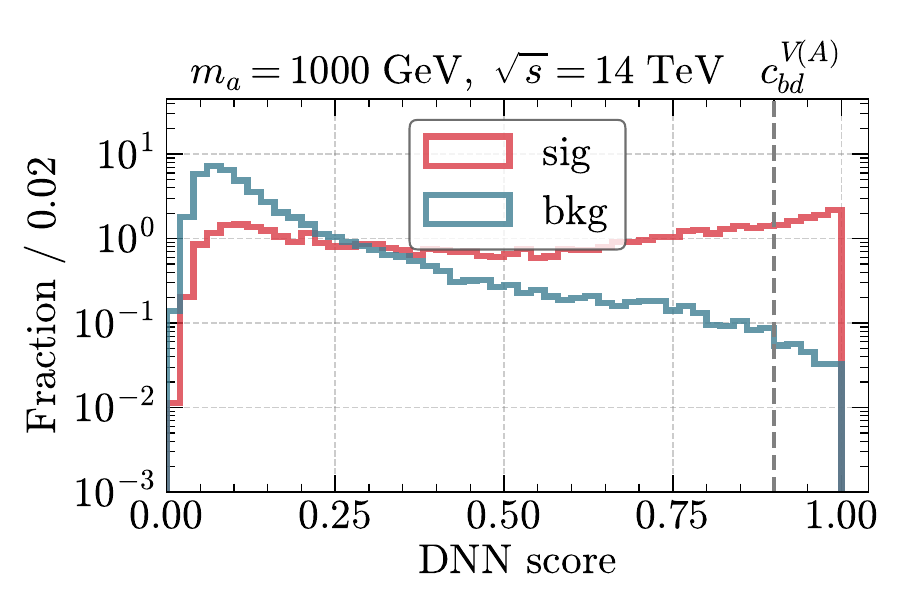} & \panel{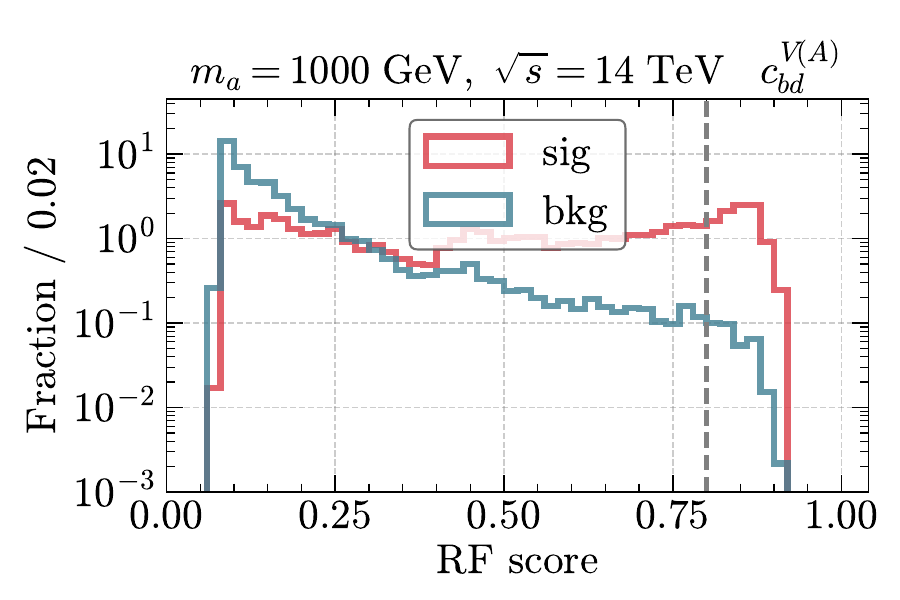} \\[4pt]

& \multicolumn{3}{c}{(a) invisible channel} \\[10pt]

\rowlab{$m_a=10~\mathrm{GeV}$} & \panel{BDT-ma10-aa-codex.pdf} & \panel{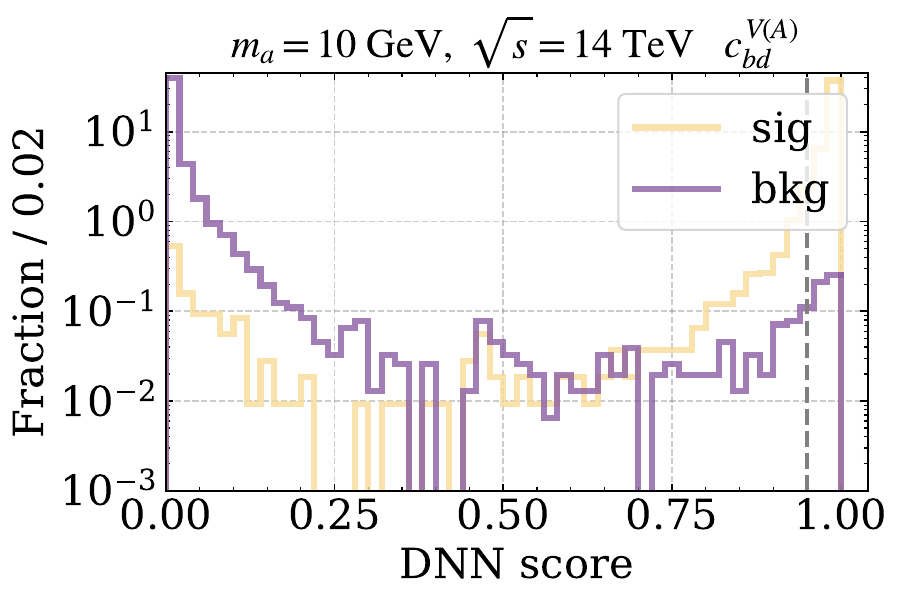} & \panel{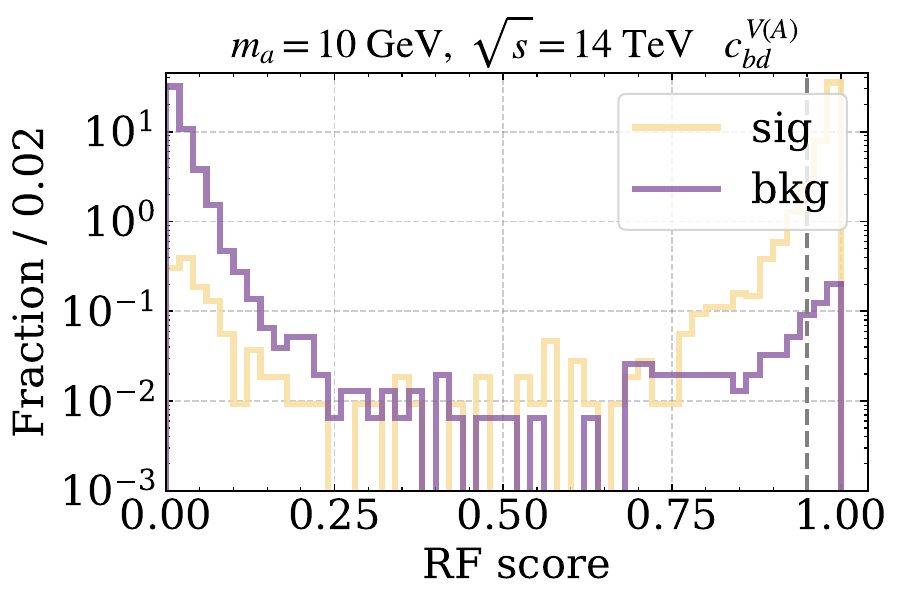} \\[2pt]

\rowlab{$m_a=1000~\mathrm{GeV}$} & \panel{BDT-ma1000-aa-codex.pdf} & \panel{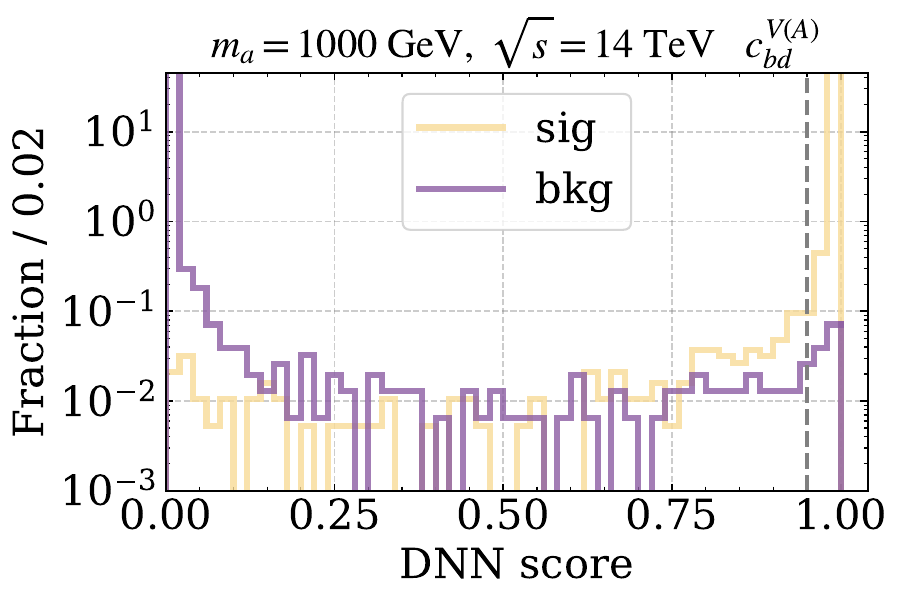} & \panel{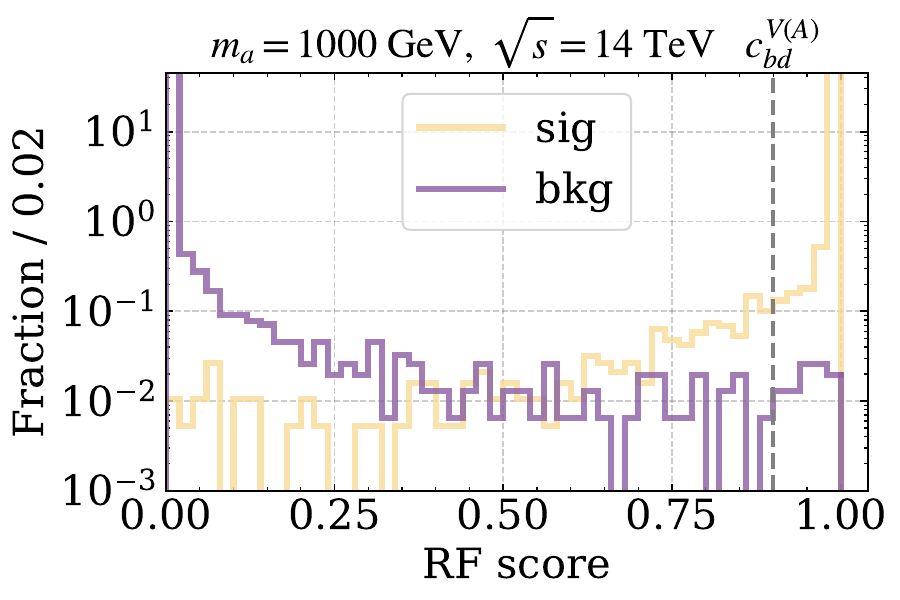} \\[4pt]

& \multicolumn{3}{c}{(b) diphoton channel} \\
\end{tabular}
\endgroup

\caption{Normalized signal and background classifier-score distributions on the test samples for the invisible channel (two rows on the top) and the diphoton channel (two rows on the bottom).
The figures in different columns compare the analyses implemented using Codex with GPT-6.2 and BDT (the 1st column), DNN (the 2nd column), or RF (the 3rd column) classifier.
Two representative benchmark masses, $m_a = 10~\mathrm{GeV}$ and $1000~\mathrm{GeV}$, are chosen.
}
\label{fig:alg-score}
\end{figure*}

\begin{figure*}[t]
\centering
\includegraphics[width=0.48\textwidth]{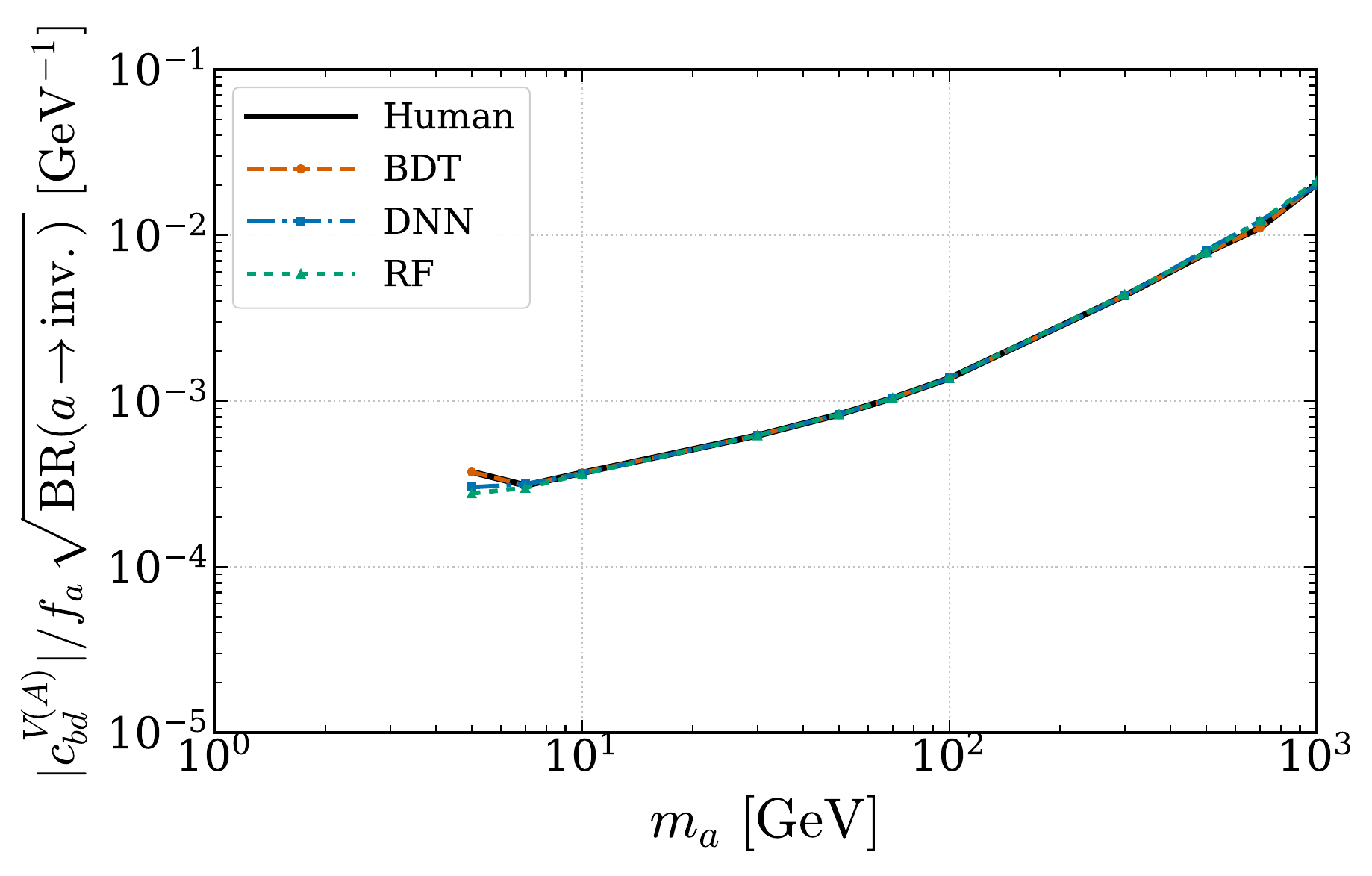}
\includegraphics[width=0.48\textwidth]{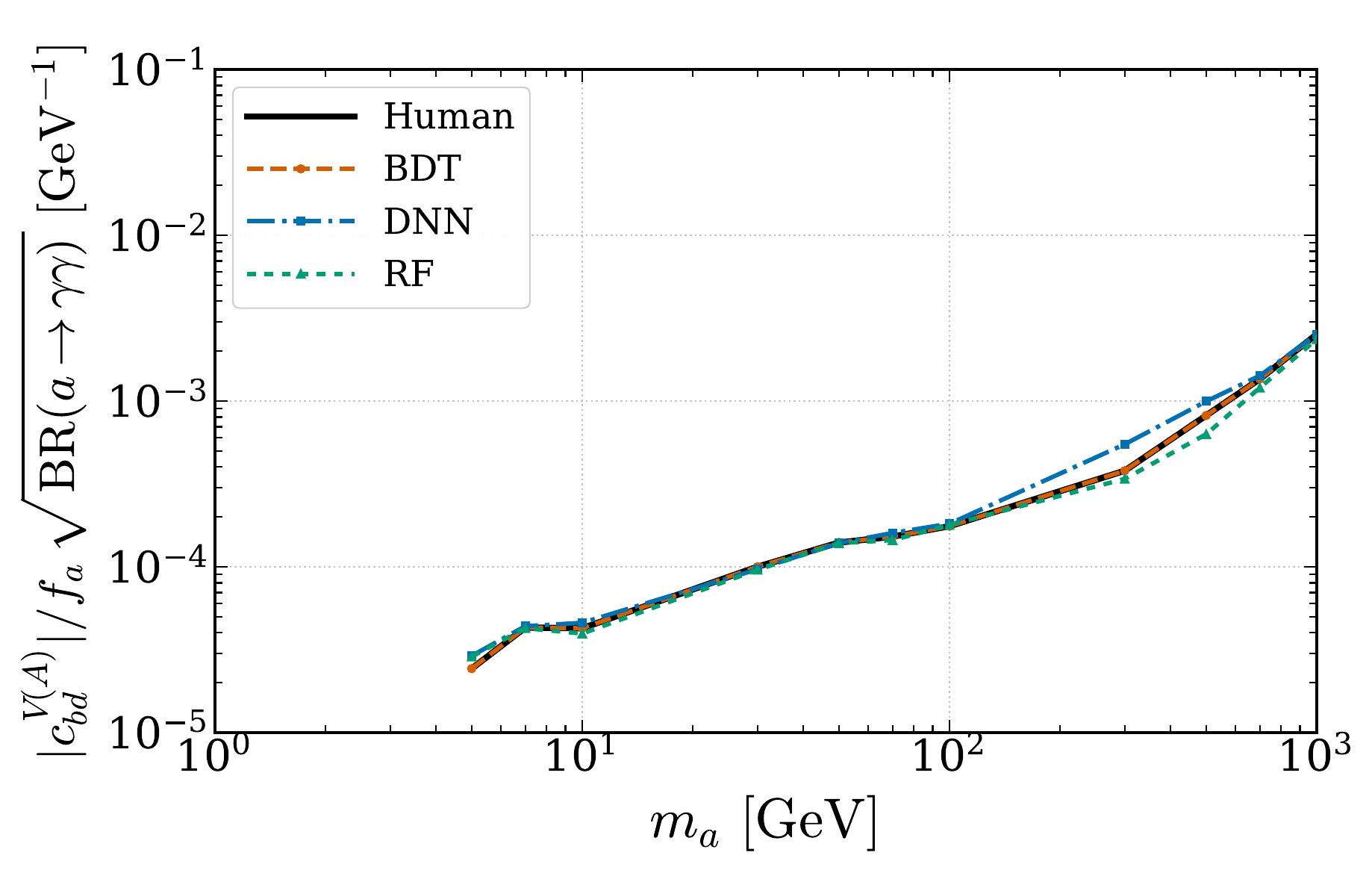}
\caption{Classifier dependent $2\sigma$ sensitivity of HL-LHC to ALP parameter $|c_{bd}^{V(A)}|/f_a\,\sqrt{\mathrm{BR}(a\to\mathrm{inv.})}$ for invisible channel (left panel) and $|c_{bd}^{V(A)}|/f_a\,\sqrt{\mathrm{BR}(a\to\gamma\gamma)}$ for diphoton channel (right panel), as a function of ALP mass.
The black solid curve is the BDT result in human work.
The orange dashed, blue dash-dotted, and green dotted curves show the BDT, DNN, and RF analyses, respectively, obtained using Codex with GPT-6.2.
The black solid curve denotes the human work result using BDT, while the colored dashed curves show the independently reproduced results from BDT (orange), DNN (blue), and RF (green) using Codex with GPT-6.2.
Each classifier uses its own optimal score cut selected on the validation sample.}
\label{fig:algorithm_comparison}
\end{figure*}

For each analysis, the score cut is selected on the validation sample by minimizing the coupling combination required to reach a significance of $2\sigma$.
Once fixed, the cut is applied to the held-out test sample to evaluate the signal and background efficiencies and the final coupling sensitivity.
In Fig.~\ref{fig:alg-score}, we present the normalized score distributions of the BDT, DNN, and RF at two representative benchmark masses, $m_a = 10~\mathrm{GeV}$ and $1000~\mathrm{GeV}$, for both the invisible (two rows on the top) and diphoton (two rows on the bottom) channels.
One can see that the score distributions of three classifiers exhibit different shapes and therefore may lead to different score cuts and sensitivities.
Tab.~\ref{tab:human_agent_inv} and Tab.~\ref{tab:human_agent_aa} also compare the BDT, DNN, and RF results at three representative ALP masses, $m_a=10$ GeV, $300$ GeV, and $1000$ GeV, for the invisible and diphoton channels, respectively.
For each classifier, we report the test AUC, the validation-selected cut, and the projected coupling sensitivity.
Similar AUC values accompany different sensitivities because the latter depend on the selection efficiencies at the chosen cut and the process normalizations.
Fig.~\ref{fig:algorithm_comparison} compares the projected coupling sensitivities of three classifiers with human work using BDT.
For the invisible channel, the three classifiers give broadly similar sensitivities across most of the ALP mass scan.
The DNN and RF improve on the BDT sensitivity in some mass regions, while the BDT performs better in others.
Consequently, no single classifier gives the strongest sensitivity throughout the scan.

\section{Conclusion}
\label{sec:Con}

We have developed \texttt{MLCollider}, a reusable AI agent skill for machine learning analyses in collider phenomenology.
Users are free to choose their interested new physics model and generate MG5 events. They can choose the observables, set the pre-selection cuts and specify how to normalize the event samples and evaluate the statistical significance.
The agent records these choices in a YAML card and produces an executable Jupyter notebook.
Together with the saved data partitions and trained models, these files allow users to inspect and reproduce each step of the analysis, from event selection to the final sensitivity estimate.

We applied \texttt{MLCollider} to ALP production via a flavor violating $b$-$d$ coupling in $pp\to b(\bar b)ja$ at the HL-LHC, assuming $\sqrt{s}=14~\mathrm{TeV}$ and an integrated luminosity of $3~\mathrm{ab}^{-1}$.
The invisible and diphoton channels provide complementary tests of \texttt{MLCollider}, as they are characterized by missing transverse momentum and a diphoton resonance, respectively.
For both channels, Codex with GPT-6.2, WorkBuddy with DeepSeek-V4.1, and Trae with Seed-2.2 reproduced the test AUCs and the optimal BDT score cuts of the manual reference analysis at every ALP mass point.
The projected $2\sigma$ coupling sensitivities agreed well with the reference results in both channels.
These results demonstrate that different agents can reproduce the prescribed BDT analysis when the input samples, data partitions, training settings, and physics assumptions are specified in advance.

Using Codex with GPT-6.2, we further demonstrated the flexibility of \texttt{MLCollider} by implementing three different classification algorithms, namely BDT, DNN, and RF.
For each classifier, we optimized the score cut on the validation sample and evaluated the signal and background efficiencies on the test sample.
We successfully implemented all three classification algorithms within the \texttt{MLCollider} workflow and obtained broadly comparable projected coupling sensitivities in both channels.

Several extensions of \texttt{MLCollider} are planned for future work.
\begin{itemize}
    \item MadGraph7 as the successor of MG5 was recently released~\cite{Argyropoulos:2026dte}. Switching to this new MadGraph platform will not change the event generation process for a given specific new physics model as the input of \texttt{MLCollider}. Nevertheless, we will update \texttt{MLCollider} version to match MadGraph7 output in future.

    \item The agent may automatically optimize the hyperparameters of ML algorithms to obtain projected constraints on new physics parameters.

    \item An expanded range of ML algorithms will allow the agent to select suitable classifiers for different physics processes.

    \item The agent will use this skill to investigate the collider phenomenology of various new physics scenarios for which no manual reference analysis is available.
    It is therefore particularly important to establish a systematic review process and a validation mechanism that enable the agent to independently assess the correctness and reliability of its own results.

    \item The longer term goal is to develop a dedicated AI agent for collider data analysis with greater autonomy in designing and implementing analysis strategies.

    \item The ultimate goal is to enable the agent to independently develop new approaches to signal-background discrimination beyond existing ML algorithms.
    These methods could help physicists further improve the sensitivity of collider searches for new physics.
\end{itemize}

\acknowledgments
T.~L. is supported by the National Natural Science Foundation of China (Grant No.~12375096). Z.~Q. is supported by the National Natural Science Foundation of China (Grant No.~12405116).
\\

\emph{The code and data required to reproduce all numerical
results in this work are available at https://github.com/ikavon/MLCollider~\cite{MLCollider}.
Codex~\cite{OpenAI:Codex} with GPT-6.2~\cite{OpenAI:GPT}, WorkBuddy~\cite{Tencent:WorkBuddy} with DeepSeek-V4.1~\cite{DeepSeek:LLM}, and Trae~\cite{ByteDance:Trae} with Seed-2.2~\cite{ByteDance:Seed} were used to generate code and identify grammatical issues in the manuscript.
All text and code were reviewed by the
authors, who take full responsibility for the work.
This work made use of XGBoost~\cite{Chen:2016btl}, Scikit-HEP~\cite{Rodrigues:2020syo}, scikit-learn~\cite{Pedregosa:2011ork}, PyTorch~\cite{Paszke:2019xhz}, Uproot~\cite{Roy:2023gzp}, Awkward~\cite{Pivarski:2020qcb}, NumPy~\cite{Harris:2020xlr}, pandas~\cite{pandas2024}, Matplotlib~\cite{Hunter:2007ouj}, and Jupyter~\cite{Kluyver:2016}.
}

\bibliography{refs}
\end{document}